\documentclass[preprint2]{aastex7}

\usepackage[utf8]{inputenc}
\usepackage{longtable}
\usepackage{graphicx}
\usepackage{amsmath,amssymb}
\usepackage{color, colortbl}
\usepackage{units}
\usepackage{hyperref}
\usepackage{natbib}
\usepackage{multirow}
\usepackage{url}
\usepackage{subfigure}

\newcommand{\diaobj}{\texttt{DiaObject}\,}
\newcommand{\diasrc}{\texttt{DiaSource}\,}
\newcommand{\diaobjs}{\texttt{DiaObjects}\,}
\newcommand{\diasrcs}{\texttt{DiaSources}\,}

\begin{document}

\title{NSF-DOE Vera C. Rubin Observatory follow-up of the sub-solar mass gravitational wave candidate S251112cm}

\author[orcid=0000-0003-3768-7515]{Shreya Anand}
\altaffiliation{KIPAC-Rubin Fellow}
\affiliation{Kavli Institute for Particle Astrophysics and Cosmology, Stanford University, 452 Lomita Mall, Stanford, CA 94305, USA}
\affiliation{Department of Physics, Stanford University, 382 Via Pueblo Mall, Stanford, CA 94305, USA}
\affiliation{SLAC National Accelerator Laboratory, 2575 Sand Hill Road, Menlo Park, CA 94025, USA}
\email[show]{sanand08@stanford.edu}

\author[orcid=0000-0002-9514-7245]{Sean MacBride}
\affiliation{Physik-Institut, University of Zurich, Winterthurerstrasse 190, 8057 Zurich, Switzerland}
\email{sean.macbride@physik.uzh.ch}

\author{Erin Howard}
\affiliation{DIRAC Institute, Department of Astronomy, University of Washington, 3910 15th Avenue NE, Seattle, WA 98195, USA}
\email{}  

\author{Eric Bellm}
\affiliation{DIRAC Institute, Department of Astronomy, University of Washington, 3910 15th Avenue NE, Seattle, WA 98195, USA}
\email{}  

\author[0000-0002-5947-2454]{Tatiana Acero-Cuellar}
\affiliation{Department of Physics and Astronomy, University of Delaware, Newark, DE 19716-2570, USA}
\email{}

\author[orcid=0000-0002-6911-1038]{Robert Armstrong}
\affiliation{Lawrence Livermore National Laboratory, Livermore, CA 94550}
\email{rearmstr@gmail.com}  

\author{Alex Drlica-Wagner}
\affiliation{Fermi National Accelerator Laboratory, P. O. Box 500, Batavia, IL 60510, USA}
\affiliation{Department of Astronomy and Astrophysics, University of Chicago, 5640 South Ellis Avenue, Chicago, IL 60637, USA}
\affiliation{Kavli Institute for Cosmological Physics, University of Chicago, 5640 South Ellis Avenue, Chicago, IL 60637, USA}
\affiliation{NSF-Simons AI Institute for the Sky (SkAI), 172 E. Chestnut St., Chicago, IL 60611, USA}
\email{}

\author[orcid=0000-0001-5422-1958]{Shenming Fu}
\affiliation{School of Fundamental Physics and Mathematical Sciences, Hangzhou Institute
for Advanced Study, UCAS, Hangzhou 310024, China}
\affiliation{Kavli Institute for Particle Astrophysics and Cosmology, Stanford University, 452 Lomita Mall, Stanford, CA 94305, USA}
\affiliation{NSF-DOE Vera C. Rubin Observatory / SLAC National Accelerator Laboratory, 2575 Sand Hill Road, Menlo Park, CA 94025, USA}
\email{} 

\author[0000-0001-6718-2978]{Kenneth Herner}
\affiliation{Fermi National Accelerator Laboratory, P. O. Box 500, Batavia, IL 60510, USA}
\email{kherner@fnal.gov}  

\author{Lynne Jones}
\affiliation{NSF-DOE Vera C. Rubin Observatory, Avd. 1500 Juan Cisternas, La Serena, Chile}
\affiliation{Aston Carter, Victoria BC, Canada}
\email{}

\author[0000-0002-8130-3593]{Kshitija Kelkar}
\affiliation{Indian Institute of Technology Bombay, Powaii, India}
\affiliation{NSF-DOE Vera C. Rubin Observatory, Avd. 1500 Juan Cisternas, La Serena, Chile}
\email{}

\author{Robert Lupton}
\affiliation{Princeton University Observatory, Peyton Hall, Princeton, NJ 08544, USA}
\email{} 

\author{Tiago Ribeiro}
\affiliation{Association of Universities for Research in Astronomy, 1331 Pennsylvania Avenue NW, Washington, DC 20004, USA}
\email{}  

\author[0000-0002-8687-0669]{Bruno O. Sánchez}
\affiliation{Aix Marseille Univ, CNRS/IN2P3, CPPM, Marseille, France}
\email{bsanchez@cppm.in2p3.fr}

\author{Ian Sullivan}
\affiliation{DIRAC Institute, Department of Astronomy, University of Washington, 3910 15th Avenue NE, Seattle, WA 98195, USA}
\email{} 

\author[0000-0003-0478-0473]{Chin~Yi~Tan}
\email{chinyi@uw.edu}
\affiliation{DIRAC Institute, Department of Astronomy, University of Washington, 3910 15th Avenue NE, Seattle, WA 98195, USA}
\affiliation{Department of Physics, University of Chicago, Chicago, IL 60637, USA}
\affiliation{Kavli Institute for Cosmological Physics, University of Chicago, 5640 South Ellis Avenue, Chicago, IL 60637, USA}

\author[orcid=0000-0001-6161-8988]{Yousuke Utsumi}
\affiliation{National Astronomical Observatory of Japan, Chile Observatory, Loos Abedules 3085, Vitacura, Santiago, Chile}
\affiliation{National Astronomical Observatory of Japan, Advanced Technology Center, Osawa 2-21-1, Mitaka, Tokyo 181-8588, Japan}
\affiliation{NSF-DOE Vera C. Rubin Observatory, Avd. 1500 Juan Cisternas, La Serena, Chile}
\email{yousuke.utsumi@nao.ac.jp}

\author[orcid=0000-0001-7113-1233]{W. M. Wood-Vasey}
\affiliation{Department of Physics and Astronomy, University of Pittsburgh, 4200 Fifth Ave, Pittsburgh, PA 15260, USA}
\email{} 

\author{Peter Yoachim}
\affiliation{DIRAC Institute, Department of Astronomy, University of Washington, 3910 15th Avenue NE, Seattle, WA 98195, USA}
\email{}

\author[0000-0002-2184-6430]{Tomás Ahumada}
\affiliation{Cerro Tololo Inter-American Observatory/NSF NOIRLab, Casilla 603, La Serena, Chile}
\email{tomas.ahumada@noirlab.edu}

\author[0000-0001-6415-0903]{Daniel Brethauer}
\affiliation{Department of Astronomy, University of California, Berkeley, CA 94720, USA}
\affiliation{Berkeley Center for Multi-messenger Research on Astrophysical Transients and Outreach (Multi-RAPTOR), University of California, Berkeley, CA 94720-3411, USA}
\email{}  

\author[0000-0002-8255-5127]{Mattia Bulla}
\affiliation{Department of Physics and Earth Science, University of Ferrara, via Saragat 1, I-44122 Ferrara, Italy}
\affiliation{INFN, Sezione di Ferrara, via Saragat 1, I-44122 Ferrara, Italy}
\affiliation{INAF, Osservatorio Astronomico d'Abruzzo, via Mentore Maggini snc, 64100 Teramo, Italy}
\email{}

\author[0000-0002-9364-5419]{Xander J. Hall}
\affiliation{McWilliams Center for Cosmology and Astrophysics, Department of Physics, Carnegie Mellon University, 5000 Forbes Ave., Pittsburgh, PA 15213, USA}
\email{xjh@andrew.cmu.edu}  

\author{Lei Hu}
\affiliation{McWilliams Center for Cosmology and Astrophysics, Department of Physics, Carnegie Mellon University, 5000 Forbes Ave., Pittsburgh, PA 15213, USA}
\email{}  

\author{Natalya Johnson}
\affiliation{Department of Physics, Drexel University, Philadelphia, PA 19104, USA}
\email{}  

\author[0000-0002-6011-0530]{Antonella Palmese}
\affiliation{McWilliams Center for Cosmology and Astrophysics, Department of Physics, Carnegie Mellon University, 5000 Forbes Ave., Pittsburgh, PA 15213, USA}
\email{}  

\author{Anastasia Alexov}
\affiliation{NSF-DOE Vera C. Rubin Observatory / NSF NOIRLab, 950 N. Cherry Ave., Tucson, AZ 85719, USA}
\email{} 

\author{Erik Dennihy}
\affiliation{NSF-DOE Vera C. Rubin Observatory / NSF NOIRLab, 950 N. Cherry Ave., Tucson, AZ 85719, USA}
\email{}

\author{Kevin Fanning}
\affiliation{SLAC National Accelerator Laboratory, 2575 Sand Hill Road, Menlo Park, CA 94025, USA}
\email{}    

\author{Narayan Khadka}
\affiliation{Kavli Institute for Particle Astrophysics and Cosmology, Stanford University, 452 Lomita Mall, Stanford, CA 94305, USA}
\affiliation{SLAC National Accelerator Laboratory, 2575 Sand Hill Road, Menlo Park, CA 94025, USA}
\email{}  

\author{Kate Napier}
\affiliation{Kavli Institute for Particle Astrophysics and Cosmology, Stanford University, 452 Lomita Mall, Stanford, CA 94305, USA}
\affiliation{SLAC National Accelerator Laboratory, 2575 Sand Hill Road, Menlo Park, CA 94025, USA}
\email{}  

\author{Alysha Shugart}
\affiliation{NSF-DOE Vera C. Rubin Observatory, Avd. 1500 Juan Cisternas, La Serena, Chile}
\affiliation{NSF NOIRLab, 950 N. Cherry Ave., Tucson, AZ 85719, USA}
\email{}  

\author{Paulina Venegas}
\affiliation{NSF-DOE Vera C. Rubin Observatory / NSF NOIRLab, Casilla 603, La Serena, Chile}
\email{} 

\author{Danica Zilkova}
\affiliation{NSF-DOE Vera C. Rubin Observatory / NSF NOIRLab, Casilla 603, La Serena, Chile}
\email{}

\author{Igor Andreoni}
\affiliation{Department of Physics and Astronomy, University of North Carolina at Chapel Hill, Chapel Hill, NC 27599-3255, USA}
\email{}

\author{Keith Bechtol}
\affiliation{Department of Physics, University of Wisconsin-Madison, Madison, WI 53706, USA}
\email{}

\author{Federica Bianco}
\affiliation{Department of Physics and Astronomy, University of Delaware, Newark, DE 19716-2570, USA}
\email{}  

\author{Robert Blum}
\affiliation{NSF-DOE Vera C. Rubin Observatory / NSF NOIRLab, 950 N. Cherry Ave., Tucson, AZ 85719, USA}
\email{}  

\author[0000-0002-8262-2924]{Michael W. Coughlin}
\affiliation{School of Physics and Astronomy, University of Minnesota,
Minneapolis, MN 55455, USA}
\email{}

\author{Gautham Narayan}
\affiliation{Department of Astronomy, University of Illinois at Urbana-Champaign, 1002 W. Green Street, IL 61801, USA}
\email{}

\author[orcid=0000-0003-0776-8859]{John Banovetz}
\affiliation{E.O. Lawrence Berkeley National Laboratory, 1 Cyclotron Rd., Berkeley, CA, 94720, USA}
\affiliation{Brookhaven National Laboratory, 20 North Technology St, Upton, NY, 11973, USA}
\email{jdbanovetz@lbl.gov} 

\author[0000-0002-1181-1621]{Hsin-Fang~Chiang}  
\affiliation{SLAC National Accelerator Laboratory, 2575 Sand Hill Road, Menlo Park, CA 94025, USA} 
\email{hfc@stanford.edu}

\author[0000-0001-9022-4232]{Johann Cohen-Tanugi}  
\affiliation{Université Clermont-Auvergne, CNRS/IN2P3, LPCA}
\email{johann.cohen-tanugi@clermont.in2p3.fr}

\author[0000-0003-2314-5336]{Anthony~M.~Englert} 
\affiliation{Physics Department, University of California, One Shields Avenue, Davis, CA 95616, USA} \affiliation{Department of Physics, Brown University, 182 Hope Street, Providence, RI 02912, USA} \email{astroenglert@gmail.com}

\author[0000-0003-4738-4251,gname='Minhee',sname='Hyun']{Minhee~Hyun} 
\affiliation{Kavli Institute for Particle Astrophysics and Cosmology, Stanford University, 452 Lomita Mall, Stanford, CA 94305, USA} 
\affiliation{Korea Astronomy and Space Science Institute, 776 Daedeok-daero, Yuseong-gu, Daejeon, 34055, Republic of Korea} 
\email{minhee51@stanford.edu}

\author[0000-0001-5982-167X,gname='Tim',sname='Jenness']{Tim~Jenness} 
\affiliation{NSF-DOE Vera C. Rubin Observatory / NSF NOIRLab, 950 N. Cherry Ave., Tucson, AZ 85719, USA} \email{tim.jenness@noirlab.edu}

\author[0000-0002-5261-5803]{Yijung Kang} \affiliation{SLAC National Accelerator Laboratory, 2575 Sand Hill Road, Menlo Park, CA 94025, USA}
\email{ykang@slac.stanford.edu} 

\author[0000-0002-4573-3027,gname='Malhar',sname='Sonaniskar']{Malhar~Sonaniskar} 
\affiliation{NSF-DOE Vera C. Rubin Observatory / NSF NOIRLab, 950 N. Cherry Ave., Tucson, AZ 85719, USA} \email{malhar.sonaniskar AT noirlab.edu}

\author[0000-0002-1431-9245,gname='Wouter',sname='van Reeven']{Wouter~van~Reeven} 
\affiliation{NSF-DOE Vera C. Rubin Observatory / NSF NOIRLab, Casilla 603, La Serena, Chile} 
\email{wouter.vanreeven AT noirlab.edu}

\begin{abstract}


The LIGO-Virgo-KAGRA (LVK) reported its first significant subsolar mass merger candidate during the last part of its fourth observing run. The candidate, S251112cm, was discovered on November 12, 2025, localized to 1681 sq. deg., at a distance of 93 $\pm$ 27 Mpc, with a false alarm rate of 1 per 4 years. Given the exceptional nature of this merger event, we triggered Target-of-Opportunity follow-up observations of the event with the NSF-DOE Vera C. Rubin Observatory, starting two days after the merger. We obtained four epochs of observations, covering $\sim35$\% of the skymap probability over $\sim800$\,deg$^2$ in $g-$ and $i-$bands, to a depth of $g\sim24.4$\,mag and $i\sim23.6$\,mag, making it one of the deepest wide-field follow-ups of a gravitational wave event to date. To mitigate the lack of existing Rubin templates, we used two complementary methods to identify transients within the skymap: DECam$-$Rubin image subtractions, using co-added DECam templates, and Rubin$-$Rubin image subtractions, using the final science epochs as templates. Our initial DECam$-$Rubin search yielded $\sim8.7$\,million \diaobjs that we systematically filtered to obtain $\sim70$ candidates that were released to the community. Our subsequent archival Rubin$-$Rubin search resulted in 9 additional candidates. We found no plausible counterpart candidates to S251112cm.
Within the observed region, our Rubin observations rule out 45-75\% of kilonova models considered. Our follow-up campaign of S251112cm heralds Rubin’s critical contribution towards community searches for electromagnetic counterparts to gravitational-wave sources in the future.

\end{abstract}



\section{Introduction} \label{sec:intro}

The Vera C. Rubin Observatory is set to revolutionize the field of multi-messenger astrophysics over the next decade. The combination of wide (9.6 deg$^2$) field of view, depth ($r\sim$24\,mag) and red sensitivity (spanning the $ugrizy$ filters) of its camera, LSSTCam \citep{lsstcam}, mounted on the Simonyi Survey Telescope, make Rubin one of the most powerful optical facilities for discovering optical counterparts to gravitational wave (GW) and neutrino events. Rubin will be especially primed for finding the faint, red, and fast-fading kilonovae (KNe) -- short-lived, optical/IR transients powered by the radioactive decay of $r$-process elements \citep{Metzger_kilonovae,Rosswog2022} --- associated with binary neutron star (BNS) and neutron star--black hole (NSBH) mergers, through dedicated Target-of-Opportunity (ToO) follow-up. Since the discovery of AT2017gfo \citep{2017gfoAUS, 2017gfoGeminiS, 2017gfoSwope, 2017gfoSwift, 2017gfoKilpatrick, 2017gfoMASTER, 2017gfoMcCully, 2017gfoShappee, 2017gfoDECam, 2017gfolanthanides, jgem2017, 2017gfoKasliwal}, the optical counterpart to GW170817 \citep{LVCGW170817}, there have been no unambiguous associations between BNS/NSBH events and electromagnetic (EM) counterparts. The discovery of more KNe would address some of the fundamental open questions in the field of astrophysics, shedding insights on the neutron star equation of state \citep{Dietrich2020, Raaijmakers2021, Saha2025}, the formation and distribution of heavy elements in our galaxy \citep{Ji+16a, Cote2018, Hotokezaka+18}, and the expansion rate of the Universe \citep{170817GWCosmology, guidorzi2017,Dietrich2020,dhawan2020, Palmese:2023beh}.

During the Legacy Survey of Space and Time \citep[LSST;][]{ivezic2019rubin}, which began in June 2026, 3\% of Rubin's time will be devoted to ToO follow-up, for which the telescope's scheduled survey operations will be interrupted due to an external trigger (GW, neutrino, galactic supernova, or hazardous asteroid) that satisfies Rubin's ToO criteria. The follow-up of BNS and NSBH mergers comprises the largest fraction of Rubin's proposed ToO budget ($\sim$75\,\%), amongst various science cases. The detailed strategy for follow-up of various ToO science cases are described in the Rubin ToO 2026 report (Margutti et al. 2026, in prep), which builds on the Rubin ToO 2024 report \citep{Andreoni2024rubin} that has since been implemented into Rubin's ToO system requirements \citep{RTN-098}.

The LIGO-Virgo-KAGRA (LVK) collaboration's Intermediate Run (IR1) scheduled to take place before its fifth observing run (O5) in $\sim$2029, in large part to maximize overlap with Rubin, will increase the chances of discovering an electromagnetic counterpart to a GW event from a Rubin ToO campaign. LVK's fourth observing run (O4) concluded in November 2025, resulting in $\gtrsim300$ binary black hole (BBH) merger candidates, and 2 confirmed and 1 potential neutron star--black hole (NSBH) merger candidates (GW230529, GW230518, S250206dm), and no binary neutron star merger (BNS) candidates detected. O4 spanned $\sim$2.5\,years, with two scheduled commissioning breaks, and over 250 significant merger candidates were released in real-time over the course of the run. 

While O4 yielded lower-than-expected BNS and NSBH event rates, the last portion of O4 brought forth the first publicly reported subsolar mass (SSM) merger candidates. Towards the end of O4, LVK's GW signal template bank was expanded to include waveforms in the SSM regime \citep{Hanna2025}. Although the LVK has not claimed the confident discovery of of an SSM merger thus far, the confirmation of an SSM merger candidate as a high-confidence event would pave the way for new channels of compact binary formation \citep{LVK2025_SSM}, as stellar processes are only expected to produce stellar mass binary mergers. SSM mergers have been theorized to originate from several possible formation channels: 1) primordial black holes (PBH) that formed from overdensities in the early Universe \citep{RiajulHaque2026}, 2) merger between a PBH and a neutron star \citep{Markin2023} 3) a High Pressure Object (HiPO) that leads to the formation of a binary neutron star system with at least one SSM NS \citep{Essick2024}, 4) disk fragmentation around the remnant of a collapsing massive star (collapsar) or the fissioning of the central core of a collapsing star into two \citep{Metzger2024SSM, Chen2025SSM, baibhav2026}, forming subsolar mass NSs.  Each channel has a different prediction for the associated EM emission. While isolated black holes are not typically expected to produce EM emission, some exotic models, such as the charged PBH model, permit EM radiation \citep{Liu2020}; alternatively if the PBH is embedded in the accretion disk of an AGN, it may produce flaring emission via merger-induced shocks, accretion, or flows \citep{Kimura2021}. On the other hand, an ssmNS+BH, NS+PBH, or ssmNS+NS merger may produce a detectable KN counterpart. Numerical relativity simulations have found enhanced dynamical mass ejection in NS+ssmNS mergers, leading to brighter KN emission compared to classical KN models \citep{Corman2026}. However, NS+PBH merger simulations instead predict redder and more fast-fading KNe \citep{Markin2023}. Finally, collapsar disk fragmentation may lead to a detectable stripped envelope SN counterpart whose energy is supplemented by $r-$process production from the merger of ssmNSs in the accretion disk surrounding the black hole remnant \citep{Chen2025SSM}. Collapsar disk fragmentation has also been hypothesized to be accompanied by a GW signal from an NSBH merger system containing a massive NS formed as the result of hierarchical mergers \citep{baibhav2026GW190814, Yang2026}. It is also possible that the KN signature would become buried in the SN emission, due to interaction with the SN photons, and never be detected. Electromagnetic observations are key for disentangling the different potential scenarios that could result in the formation and merger of SSM objects.

In August 2025, the detection of the subthreshold SSM merger candidate S250818k \citep{gcn41437} spurred a multi-wavelength follow-up campaign to search for a counterpart. Follow-up of the event by the Zwicky Transient Facility yielded one potential candidate counterpart, AT\,2025ulz \citep{Kasliwal2025ulz, Hall2025ulz, Franz2025ulz, Gillanders2025ulz, Yang2025ulz, 2026ApJ..1001L..20H}, which initially exhibited rapid KN-like fading behavior, but was eventually classified as a SN IIb based on its double-peaked lightcurve and spectra, although it exhibited unusually red colors. AT\,2025ulz was proposed as a possible ``superkilonova" (SKN) counterpart resulting from the disk fragmentation of a stripped-envelope SN's central remnant \citep{Kasliwal2025ulz, Chen2025SSM}, though other teams did not find any plausible association between AT\,2025ulz and S250818k \citep{Gillanders2025ulz, Franz2025ulz, Ackley2026}. A few months later, in November 2025, S251112cm \citep{gcn42650} was discovered with a False Alarm Rate (FAR) of 1 in 4\,yr, passing the threshold for public alert release, making it the most confident SSM merger candidate detected to date. Given the exceptional nature of the event and its close proximity, many wide field-of-view telescopes began following up the event in search of a counterpart, including but not limited to, Gravitational wave Transient Observer \citep[GOTO-South;][]{Goto2020, goto2022, goto2024}, BlackGEM \citep{blackgem2016, blackgem2024}, Swift X-Ray Telescope \citep{swift2004, swift2005}, Wendelstein \citep{wendelstein2016, wendelstein2010}, Zwicky Transient Facility \citep[ZTF;][]{Graham2018, Bellm2018, Kasliwal2020kn, AhumadaAnand2024}, Dark Energy Camera \citep{decam2015}, Global Rapid Advanced Network Devoted to the Multi-messenger Addicts \citep[GRANDMA;][]{Grandma2020}, Panoramic Survey Telescope and Rapid Response System \citep[Pan-STARRS;][]{ps12016}, Asteroid Terrestrial Last-Alert System \citep[ATLAS;][]{atlast2018, atlas2020}, Einstein Probe \citep{ep2022, ep2025}, Wide Field Survey Telescope \citep[WFST;][]{wfst2023}, J-GEM \citep{jgem2016, jgem2017}, Glowbug \citep{glowbug2020, glowbug2022}, SVOM \citep{svom2016, svom2022}, and the Korea Microlensing Telescope Network \citep[KMTNeT;][]{kmtnet2023, kmtnet2024}. After analyzing all candidates reported to the transient name server from the follow-up campaigns of S251112cm using a novel scoring framework, \citet{Vieira2026} concluded that there were no compelling candidate counterparts. Galaxy-targeted searches conducted with the WFST \citep{WFST2026} and with UKIRT \citep{Paek2026} also revealed no plausible counterpart. Joint analysis of the Pan-STARRS, ATLAS, and reported Rubin candidates also revealed no potential counterpart associations \citep{Smith2026}. \citet{Hall2026adtq} highlighted a SN IIb, SN\,2025adtq, in potential spatial and temporal coincidence with S251112cm; further associations between SNe IIb and SSM mergers are required in order to confirm whether SNe IIb are viable counterparts to SSM mergers.

Here, we report on the follow-up of S251112cm with the 9.6 deg$^2$ field-of-view LSST Camera mounted on the 8.4-m Simonyi Survey Telescope at the Vera C. Rubin Observatory. This campaign marks the very first comprehensive search for an EM counterpart to a GW event with Rubin, and one of the deepest wide-field optical searches for an EM counterpart to a GW merger ever conducted. In the sections that follow, we describe the GW discovery of S251112cm (Sec.~\ref{sec:gw_discovery}), Rubin ToO observations (Sec.~\ref{sec:ToO_obs}), image processing (Sec.~\ref{sec:processing}), candidate vetting (Sec.~\ref{sec:candidates}), constraints on KN emission (Sec.~\ref{sec:kn-models}), the search for candidate SKNe, and our conclusions.

\section{GW Discovery} \label{sec:gw_discovery}
On November 12, 2026, at 15:19:22.362 UTC, the SSM merger candidate S251112cm was seen in the two LIGO GW detectors and the Virgo GW detector. The candidate was triggered solely by the MBTA SSM pipeline, which is the only search that provides online coverage for this region of parameter space \citep{gcn42690}. The chirp mass of S251112cm falls in the (0.1, 0.87) $M_\odot$ mass bin with 99\% probability. Its EMBright property of HasSSM $> \,0.99$, along with $M_\mathrm{chirp} < \,0.87\, \mathrm{M_{\odot}}$ suggest that, if astrophysical, at least one of the compact binary components of S251112cm must be $<\,1\,\mathrm{M_{\odot}}$ with 99\% confidence. Since there is only an 8\% probability that one of the merger components is a neutron star with a mass between 1 and 3$\mathrm{M_{\odot}}$ (HasNS$=0.08$), there is a strong possibility that, if S251112cm is indeed astrophysical, both of the merger components are in the subsolar mass regime \citep{gcn42690}. In contrast, S250818k, with HasNS$> \,0.99$, may have had one stellar mass and one subsolar mass merger component, based on its EMBright probabilities \citep{gcn41437}.

The initial Bayestar skymap for S251112cm spanned 1220\,deg$^2$, with lobes of probability split across both Northern and Southern Hemispheres. Later offline analysis with the Bilby pipeline localized the event to 1681\,deg$^2$ and pinned the event to a very nearby distance of $93 \pm 27$\,Mpc. 

\section{Target-of-Opportunity Observations} \label{sec:ToO_obs}
Although SSM mergers do not meet the standard criteria for automatically triggering a Rubin ToO, the opportunity to probe new physics with dedicated observations of the accessible portion of the skymap of S251112cm largely motivated the decision to trigger Rubin. This decision was made based on input from the newly formed Rubin ToO advisory committee and approval from Rubin's leadership. At the time of the event, Rubin had recently transitioned from its commissioning phase to its early operations phase, a period of system optimization prior to the start of the LSST survey. During this transition period, both Rubin's data quality and acquisition rate were variable, and not all data products expected during LSST operations were available. 

Under this early operations phase, science observations were balanced against other early-operations optimizations tests, and half-nights were allocated to observe the area of interest of S251112cm. The ToO observations were triggered through manual intervention, different from the automated observation ToO mode, which is responsible for a majority of the planned ToO observations \citep{MacBride2026}. 


Observations of S251112cm commenced on the night of November 15 2025, at 01:49:27 UTC. From Cerro Pachón, the Southern lobe of the multi-lobed skymap (spanning $\sim$850~sq.~deg.) was observable. Based on the ToO advisory committee's recommendations, we adopted a strategy of tiling the region in the LSST $g-$ and $i-$bands, with 30\,s per visit. Each epoch (repeat observation of the relevant sky area) spanned two nights, with the individual epochs scheduled on nights 0, 2, 4 and 6 after the start of observations. No observations were taken on 2025-11-20 due to engineering system optimization. ToO observations concluded on 2025-11-22. Over the course of the observing campaign, Rubin covered a cumulative probability of 35.7\% in $g-$ and $i-$bands, attaining an overall median depth of $\sim$24.4 (23.6)\,mag $g-$ ($i-$) band. The effective areal and probability coverage (corrected for losses due to chip gaps and a bad detector), along with the median limiting magnitudes achieved per night are summarized in Table~\ref{tab:obs_stats}. 

\begin{table*}[]
    \centering
    \begin{tabular}{|c|c|c|c|c|c|c|}
    \hline
       Date & $g$-band coverage & $g$-band prob. & $g$-band depth& $i$-band coverage & $i$-band prob. & $i$-band depth \\
       (CLT) & (deg$^2$) & (\%) & (mag) & (deg$^2$) & (\%) & (mag) \\
       \hline
       2025-11-14  & 454.90 & 32.92 & 24.76 & 411.1 & 30.92 & 23.72 \\
       \hline
       2025-11-15 & - & - & - & 45.10 & 2.00 & 23.30 \\
       \hline
       2025-11-16 & 410.7 & 29.35 & 24.18 & 451.5 & 32.90 & 23.25 \\ 
       \hline
       2025-11-17 & - & - & - & 9.5 & 0.41 & 23.23 \\
       \hline
       2025-11-18 & 415.3 & 30.81 & 24.23 & 278.2 & 20.60 & 23.54 \\
       \hline
       2025-11-19 & 44.5 & 2.24 & 24.39 & 174.7 & 12.32 & 23.62 \\
       \hline
       2025-11-21 & 451.0 & 32.65 & 24.54 & 258.8 & 17.87 & 23.66 \\
       \hline
       2025-11-22 & - & - & - & 200.7 & 15.42 & 23.71 \\
       \hline
    \end{tabular}
    \caption{Areal coverage, cumulative probability, and limiting magnitudes achieved in observations of S251112cm. In contrast to Figure 1, the probability and areal coverage accounts for losses due to chip gaps and a dead detector.}
    \label{tab:obs_stats}
\end{table*}

Since Rubin had not previously observed most of the accessible portion of the localization of S251112cm, the majority of the observed region did not have existing template coverage. A small portion of the skymap spanning $\sim$15\,deg$^2$ had pre-built Rubin templates due to overlap with the ELAISS-S1 deep drilling field. We promptly disseminated alerts from this small patch of the localization to alert brokers internally for vetting. No promising new transients were found from these alerts.

\begin{figure*}
    \centering
    \includegraphics[width=\textwidth]{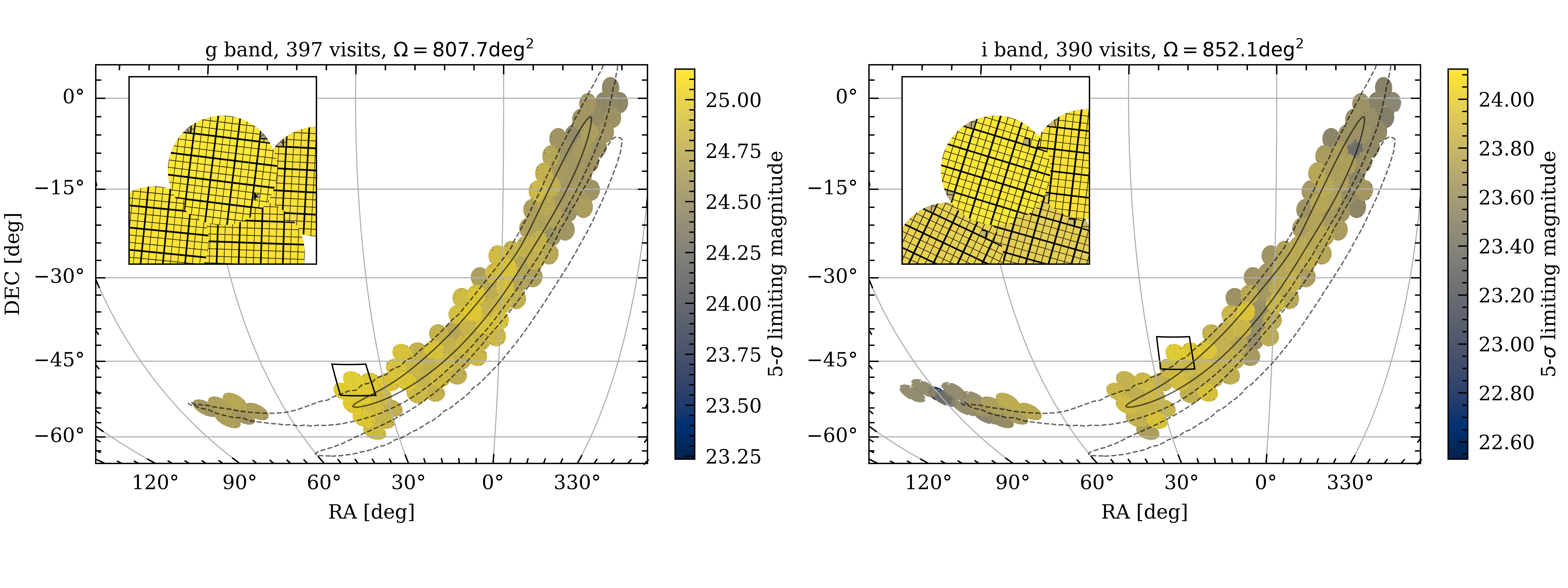}
    \caption{Areal coverage of the best single-visit depth achieved by Rubin in its $g-$ and $i-$band imaging within the localization of S251112cm. Gaps between CCDs and rafts in the LSSTCam focal plane are shown with the thin and thick black lines, respectively. A 1.75 degree vignetting radius is applied to each LSSTCam pointing.}
    \label{fig:rubin_coverage_gi}
\end{figure*}

In addition to the ToO observations, Rubin serendipitously covered parts of the GW localization between 2025-11-12 and 2026-01-06 (during the timeframe covered by Data Preview 2), supplementing the ToO observing campaign in the $urz-$bands. Figure~\ref{fig:rubin_coverage_gi} shows the tiled areal coverage, number of visits per filter, and best single-visit depth during the ToO campaign in $g-$ and $i-$bands. Figure~\ref{fig:rubin_coverage_ugrizy} also includes the additional serendipitous coverage in the $urz-$bands. The quoted numbers for areal coverage do not account for losses due to chip gaps.

\section{Image Processing} \label{sec:processing}
\subsection{DECam $-$ Rubin}

To perform difference imaging of the remainder of the observed region, we devised a custom image processing task to construct DECam templates from the DECam Local Volume Exploration survey Data Release 3 \citep[DELVE DR3;][]{DrlicaWagner2022DELVE}\footnote{DELVE DR3 Publication in preparation, for more information visit \href{https://datalab.noirlab.edu/data/delve\#delve-dr3}{\text{https://datalab.noirlab.edu/data/delve\#delve-dr3}} or review \textsection 2.2 from \cite{2026ApJ..1000...87T}.}. DELVE compiles all science grade DECam images, including images from the Dark Energy Survey \citep[DES;][]{Abbott2021DES}, into one dataset. We use DELVE as reference images for LSSTCam search images, since no previous Rubin templates of the relevant sky region existed. Once the templates were built, we employed standard LSST data release production pipelines to conduct image subtraction and obtain photometry of the single-visit difference images \citep{rubin_pipelines}.

For the purpose of this study, the most relevant outputs of the pipeline were the resulting \diaobj tables, containing the properties of time-varying objects from one or more spatially related \diasrc detections (such as the RA, Dec, and other aggregate lightcurve statistics), as well as the \diasrc tables, containing additional properties of the individual detected alerts (including flux information, bandpasses, timestamps, etc.). The individual \diaobj and \diasrc tables from each night of observation covering the skymap were then re-associated into a chained \texttt{ButlerCollection}\footnote{\url{https://pipelines.lsst.io/py-api/lsst.daf.butler.ButlerCollections.html}}. We then access the data from all observations contained in the collection using \texttt{lsst.daf.butler} \citep{lsst_butler}. Our alert filtering and crossmatching is performed using Jupyter notebooks developed on the Rubin Science Platform hosted on the US Data Facility (USDF-RSP).

\subsection{Rubin $-$ Rubin processing}

The image processing pipeline was run twice: once, using the DECam templates, to support the identification of a counterpart on shorter timescales following the observing campaign (DECam-Rubin), and the second time after all Rubin single-visit images covering the localization region had been re-processed for release in Data Preview 2 \citep[DP2]{dp2_dataset, RTN-115}. The second iteration of processing was performed using the last epoch of Rubin observations as templates, taken $\sim$9\,days after the merger, using images taken on 2025-11-21 and 2025-11-22 (hereafter, Rubin$-$Rubin). Additional details regarding the choice to use Rubin templates, rather than DECam templates, are included in Appendix~\ref{sec:decam_rubin_pilot}.

\section{Candidate vetting} \label{sec:candidates}
The unknown nature of a candidate counterpart to a SSM merger poses significant challenges in constructing a set of candidate vetting criteria that would successfully reduce the large volume of detected alerts in the localization region to a reasonable number of candidates, while not inadvertently excluding any candidates that could plausibly be related to the event. To this end, we imposed a set of alert filtering criteria to identify candidates of interest, and then crossmatched them with external catalogs to rule out potential contaminants. The alert filtering described below includes the final set of cuts used on the Rubin-Rubin stream. The methodology for filtering the DECam-Rubin stream used a slightly modified set of filtering criteria, which are described in \citet{gcn43257}. These filtering criteria reduced 8.7 million alerts from the full observational campaign to a set of 68 candidates that were disseminated to the community (see Sec.~\ref{sec:decam_rubin_candidates} for more details).

\subsection{Methodology: Basic alert filtering} \label{subsec:real}
To distinguish real alerts from artifacts in difference images, we first required that alerts in the \diasrc table pass the following basic quality cuts:
\begin{itemize}
    \item \texttt{isDipole}$=$False: exclude dipole artifacts from the \diasrc tables
    \item \texttt{reliability} $>\,0.5$: exclude \diasrcs that have low reliability scores
    \item \texttt{SSObjectId}$=$0: exclude any \diasrcs that have been associated with a solar system moving object
    \item \texttt{shape\_flag}, \texttt{centroid\_flag}, \texttt{psfFlux\_flag}, \texttt{psfFlux\_flag\_edge} and \texttt{apFlux\_flag} are False: exclude \diasrcs with photometric or PSF flags
    \item \texttt{pixelFlags\_bad}, \texttt{pixelFlags\_cr}, \texttt{pixelFlags\_saturated}, \texttt{pixelFlags\_streak}, \texttt{pixelFlags\_nodata} are False: remove \diasrcs that have pixel flags that could affect the fidelity of the measured PSFs
    \item \texttt{glint\_trail}=False: remove artifacts due to rotating space junk that appear as \diasrcs
    \item \texttt{extendedness}$<\,1$: exclude \diasrcs with elongated (non-circular) PSFs
\end{itemize}

With this subset of ``good'' \diasrcs, we then filtered the \diaobj table to keep only \diaobjs that have at least two ``good'' \diasrcs. Importantly, this approach ensured that we only kept objects that have at least two high fidelity detections.

\subsection{Methodology: False positive rejection} \label{subsec:xmatch}

In addition to the basic cuts described above, we require all candidates to be detected over multiple nights, and have at least three detections in two filters. We also ensured that the coordinates of the \diaobj (i.e. ra, dec) fall inside the 95\% credible region of GW skymap. 
To avoid contaminating our KN candidate list with known impostors, we crossmatched the subset of \diaobjs that passes both our basic data quality criteria and our light curve-based filtering to a number of external catalogs using astroquery's XMatch functionality. First, we remove potential AGN contaminants from our list. We crossmatched our \diaobj table to the updated ALLWISE Data Release \citep{Cutri2021} and exclude candidates that are within 3" of the center of a galaxy with $w1 - w2 > 0.8$, based on the AGN loci in the WISE color-color diagram \citep{StAs2012, Wright2010}. We also crossmatched to the Million Quasars catalog, version 8 \citep{Flesch2023Milliquas} and reject sources within 3" of a cataloged quasar. 

Next, we rejected stellar sources via a crossmatch to the Gaia Data Release 3 main source catalog \citep{Gaia2023}. Specifically, we excluded any \diaobjs that are within 3" of a Gaia source that has a measured parallax (with an uncertainty of $< 1\,$mas) or a RA/Dec proper motion measurement. Furthermore, we rejected sources that have $N_\mathrm{d} > 3$ in crossmatches to the Pan-STARRS Point Source Catalog (PSC), following \citet{TaMi2018}. 

\subsection{Tiered light curve-based filtering}
Rather than rejecting candidates based on strict light curve evolution cuts, we instead adopted a tier-based filtering system that allows us to prioritize candidates that are most interesting to our search without eliminating any source that could be the true counterpart. Below, we described the first two light curve vetting tiers.

\textbf{Tier 2 -- not flat:} We performed light curve-based filtering to exclude any objects that exhibit flat evolution. Objects that show little-to-no variation over the course of 4 observational epochs and across two filters could arise from statistical noise variations between the science and template images of a particular field. If an object with flat evolution is truly transient in nature, it is unlikely to be associated with this SSM event; the light curve of a young stripped-envelope SN or a KN counterpart is expected to reveal relatively fast rising or fading behavior within the first few days of detection.  
We therefore set a loose threshold for the evolution rate of a \diaobj to be $|\alpha| > 0.05\,\mathrm{mag}\,\mathrm{day^{-1}}$ to pass our vetting criteria. To measure the evolution rate we estimated the peak magnitude and calculated both the rise rate and fade rate relative to peak; if either quantity was larger than the threshold, the candidate passed our criteria. Furthermore, we imposed the requirement that each candidate must have at least 3 detections in two filters ($g-$ and $i-$bands) and a minimum baseline of 0.5\,d. A total of 12 candidates pass our Tier 2 detection criteria.

\textbf{Tier 1 -- fast ($|\alpha| > 0.3\,\mathrm{mag}\,\mathrm{day^{-1}}$) evolution:}
In order to highlight potential candidates of interest that may be associated with KNe, we apply further cuts to identify fast-evolving candidates. Based on past analyses of KN models \citep[e.g.][]{Andreoni2020kn}, KNe are expected to evolve with $|\alpha| > 0.3\,\mathrm{mag}\,\mathrm{day^{-1}}$, where $|\alpha|$ is the evolution rate measured from the light curve. We label any candidates that exhibit fast evolution by these criteria as Tier 1. No candidates from the Rubin$-$Rubin stream pass these criteria to be flagged as fast-evolving.

\subsection{Distance consistency} \label{subsec:photoz}
We conduct additional crossmatching to a custom galaxy catalog provided by the NASA/IPAC Extragalactic Database Gravitational Wave Follow-up (NED-GWF) service containing galaxies from NED's local volume sample within the 3-D localization volume of S251112cm \citep{gcn42693} to highlight candidates of interest that may reside in low-redshift galaxies. Given that low-redshift galaxies consistent with the localization volume appear extended on the sky, we set a conservative physical matching radius of 50\,kpc for our crossmatch to galaxies in the NED-GWF, which corresponds to $\sim$116\,\arcsec\,at the median GW distance of 93 Mpc for this event. In reality, many of the Tier 1 candidates are likely to be associated with distant galaxies outside the volume. To identify which candidates are likely too distant, we conduct an additional crossmatch to the Legacy Survey Data Release 10 (LS DR10) photometric redshift catalog. In the table below, we report candidates along with their photometric redshifts from LS DR10 (if available), requiring that the host galaxy's $z_\mathrm{mag} < 21$ and a maximum separation of $< 23$'', which corresponds to a physical distance of 10 kpc at a distance of 93\,Mpc.

\textbf{Tier 0 -- not slow and consistent redshift:}
Finally, we check for candidates that pass Tier 2 and crossmatch to within 116\,\arcsec of a NED-GWF galaxy. No candidates were found to be consistent with our Tier 0 criteria.

\subsection{Visual Inspection}
After candidates passing each of the tiers have been selected, we then perform visual vetting of all \diasrcs associated with all \diaobjs passing these tiers to identify transient-like sources. 3-panel cutouts featuring science, template, and difference image, along with their statistics, are generated using a modified version of the \texttt{PlotImageSubtractionCutoutsTask}\footnote{\url{https://pipelines.lsst.io/modules/lsst.analysis.ap/tasks/lsst.analysis.ap.PlotImageSubtractionCutoutsTask.html}} to read in the custom image subtractions. We eliminate sources that are likely stellar (spatially coincident with a star in the template image), template and background mismatch artifacts, and other kinds of artifacts that were not filtered out in the initial basic vetting criteria (sec.~\ref{subsec:real}).




\section{Candidates}
In this section, we describe the final set of candidates that survived our alert filtering cuts from the DECam $-$ Rubin and Rubin $-$ Rubin datasets.

\subsection{Candidates from the DECam $-$ Rubin processing} \label{sec:decam_rubin_candidates}
Our initial search yielded 68 candidates that were reported to the Transient Name Server and released to the community about $\sim$45\,days after the GW merger. Amongst those candidates, 15 of them were previously detected by other surveys. We can rule out 28 of those candidates as too far to be associated with the GW event, based on their 95\% confidence lower limit on the LS DR10 photometric redshift being larger than z$>0.04$ (which corresponds to more than the median GW distance+3$\sigma$). We mark these candidates as ``far'' in the Rejection column of Table\ref{tab:candidates}.

Amongst the remaining candidates, eight were first detected more than 4 days before the merger, and therefore are too old to be associated with S251112cm (see \citealt{Hall2026adtq} for a justification of the time-windows for a SKN counterpart). 3 candidates are likely stellar or variable. The remainder of the candidates can be ruled out based on their photometric properties alone, and can be categorized as: 1) fading/slow evolution and 2) flat evolution. Both of these photometric behaviors are inconsistent with the expected behavior of a KN (fast-fading) or a young stripped envelope SN (fast-rising). In the case of a double-peaked SN IIb, the first peak from shock-breakout is expected to emerge over the course of a few days and evolve quickly \citep{Woosley1994IIb}; thus slow/fading and flat evolution are both inconsistent with a Type IIb SN lightcurve over the timescale probed by this analysis. 

All of the Rubin candidates were examined, ranked, and vetted by \citet{Vieira2026}. They highlight four candidates that meet their criteria of a) distance falls within the localization volume, b) sufficient photometry to distinguish between the different models considered and c) sufficient photometry to measure the evolution of these transients. These four candidates are: AT\,2025adin and AT\,2025ailp (KN-like), and AT\,2025admd and AT\,2025ails (SKN-like). AT\,2025adin exhibits fading behavior in both $g-$ and $i-$bands, but only fades by 0.35 mag over the course of 7 days, which is much slower than the expected evolution of a KN ($\sim0.3$\,mag day$^{-1}$). AT\,2025ailp fades by $\sim$0.8 mag in 3 days in the $g-$band, but its nearly flat $r-$band evolution is inconsistent with KN models. AT\,2025admd exhibits slow fading behavior consistent with an old SN \citep{Hall2026adtq}. AT\,2025ails shows flat evolution in $g-$band, which is inconsistent with the expected evolution of a young stripped-envelope SN. 

\begin{figure*}
    \centering
    \includegraphics[width=0.5\textwidth]{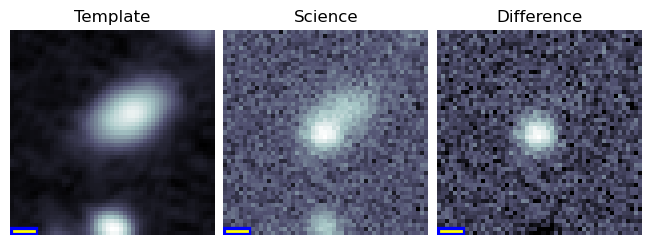}\includegraphics[width=0.5\textwidth]{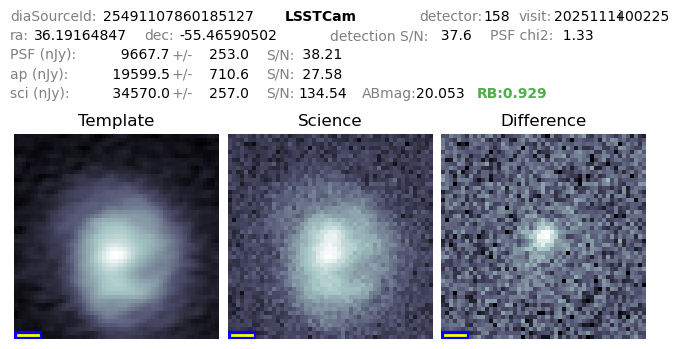}
    \includegraphics[width=0.5\textwidth]{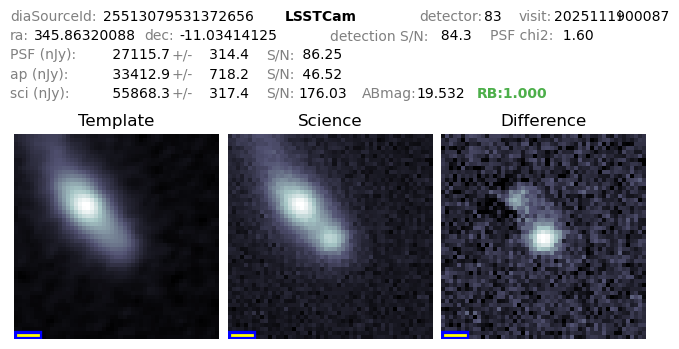}\includegraphics[width=0.5\textwidth]{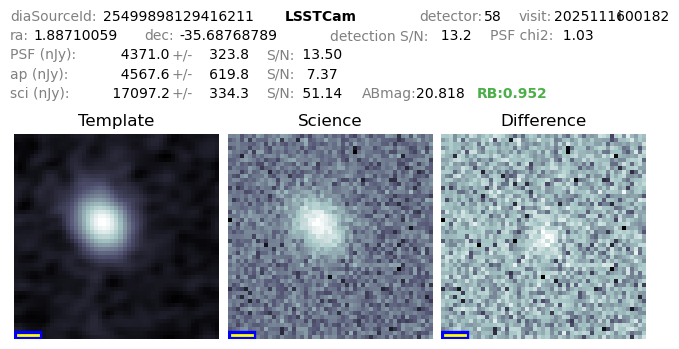}
    \caption{$i-$band cutout images (template, science, difference) of DECam-Rubin image subtractions of the four candidates highlighted by the TROVE team. The metadata displayed above each cutout contains the diaSourceId, visit ID, coordinates, fluxes, SNRs, and reliability scores for each detection. Top panel (from left to right): KN-like candidates AT\,2025adin and AT\,2025ailp. Bottom panel (from left to right): SKN-like candidates AT\,2025admd and AT\,2025ails.}
    \label{fig:decam_rubin_cutouts}
\end{figure*}

\begin{figure*}
    \centering
    \includegraphics[width=0.5\textwidth]{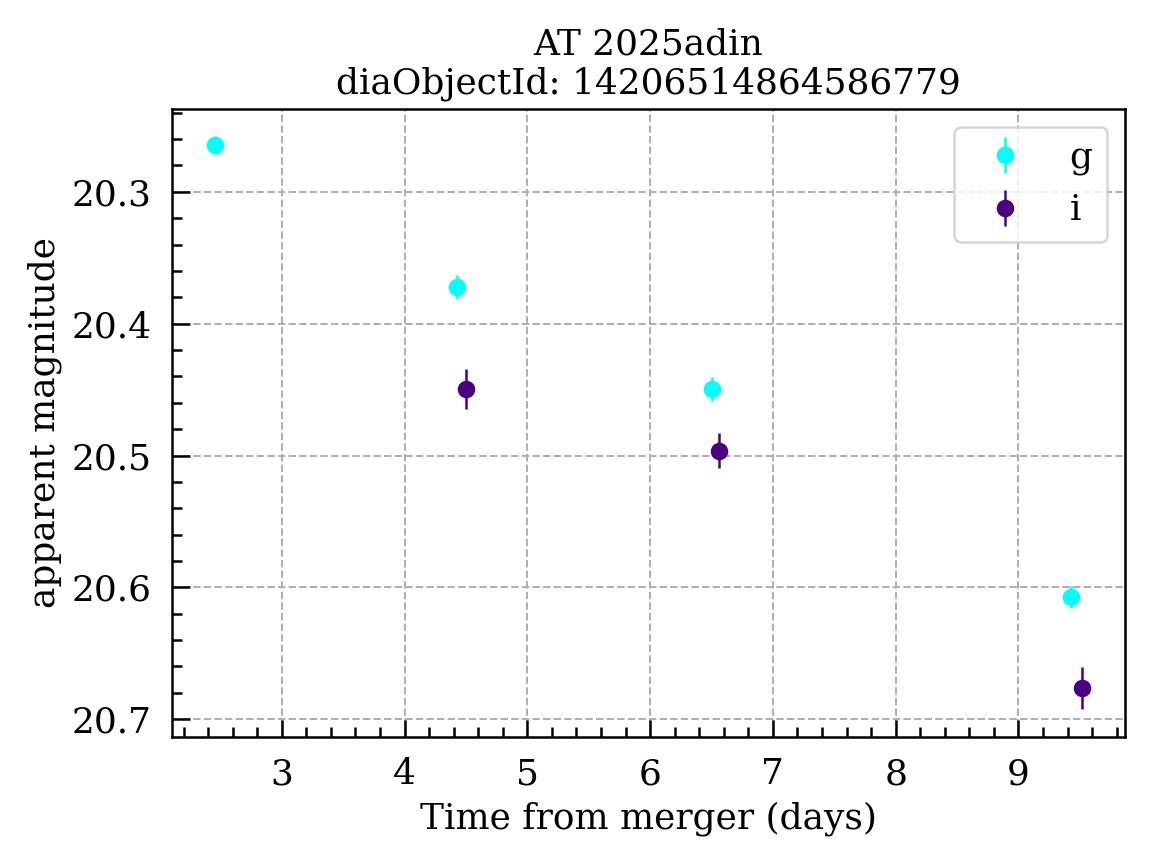}\includegraphics[width=0.5\textwidth]{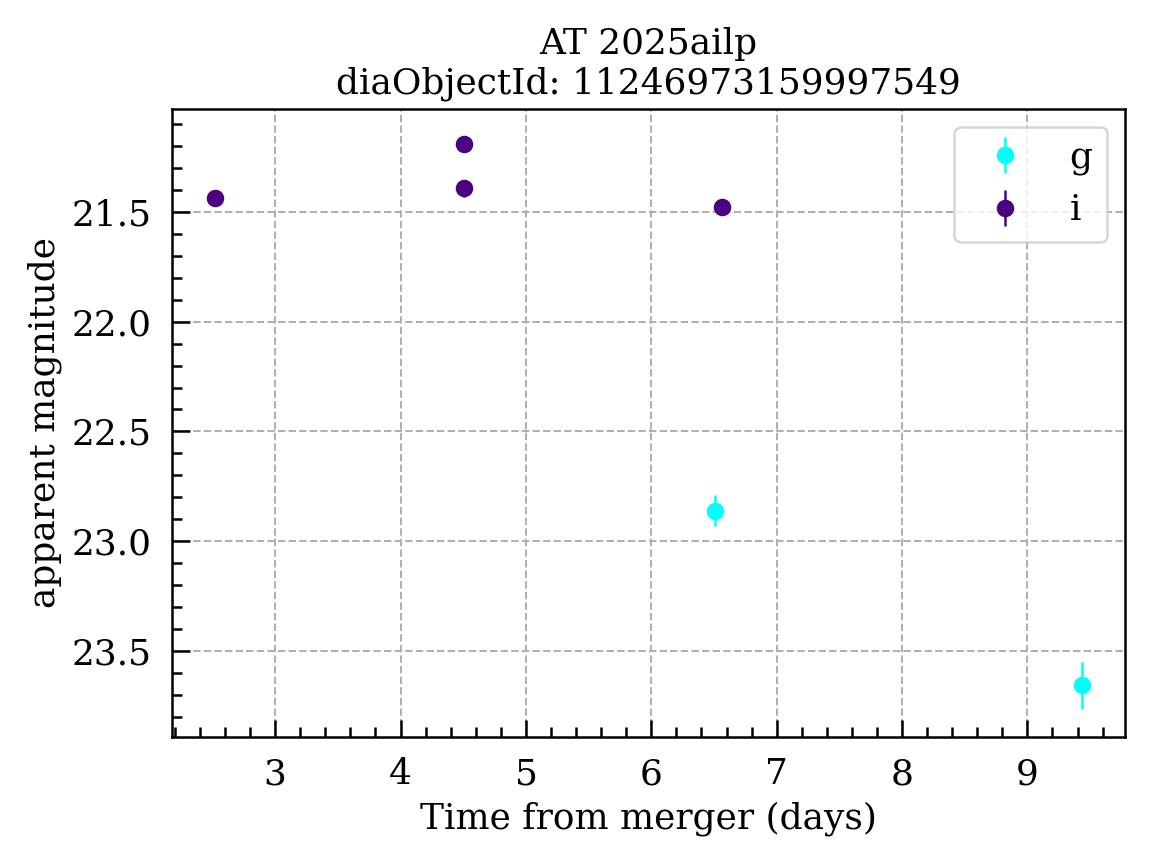}
    \includegraphics[width=0.5\textwidth]{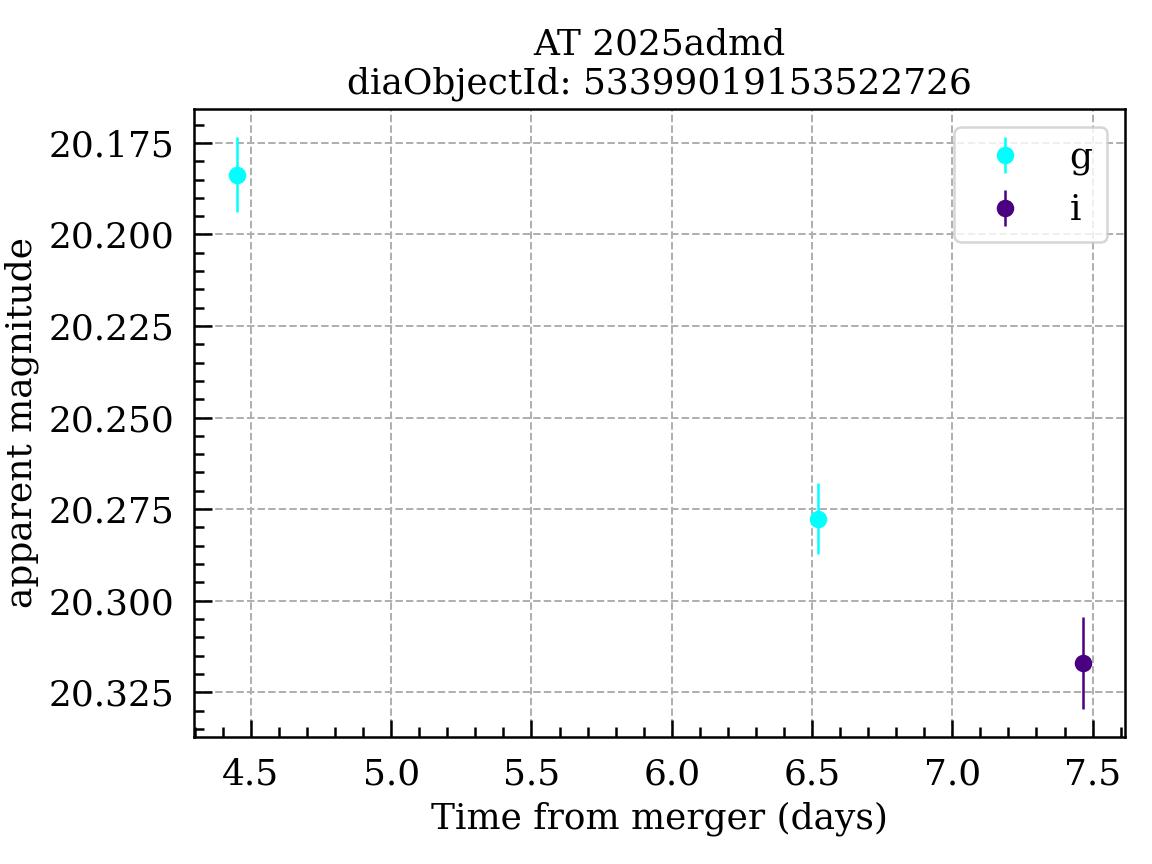}\includegraphics[width=0.5\textwidth]{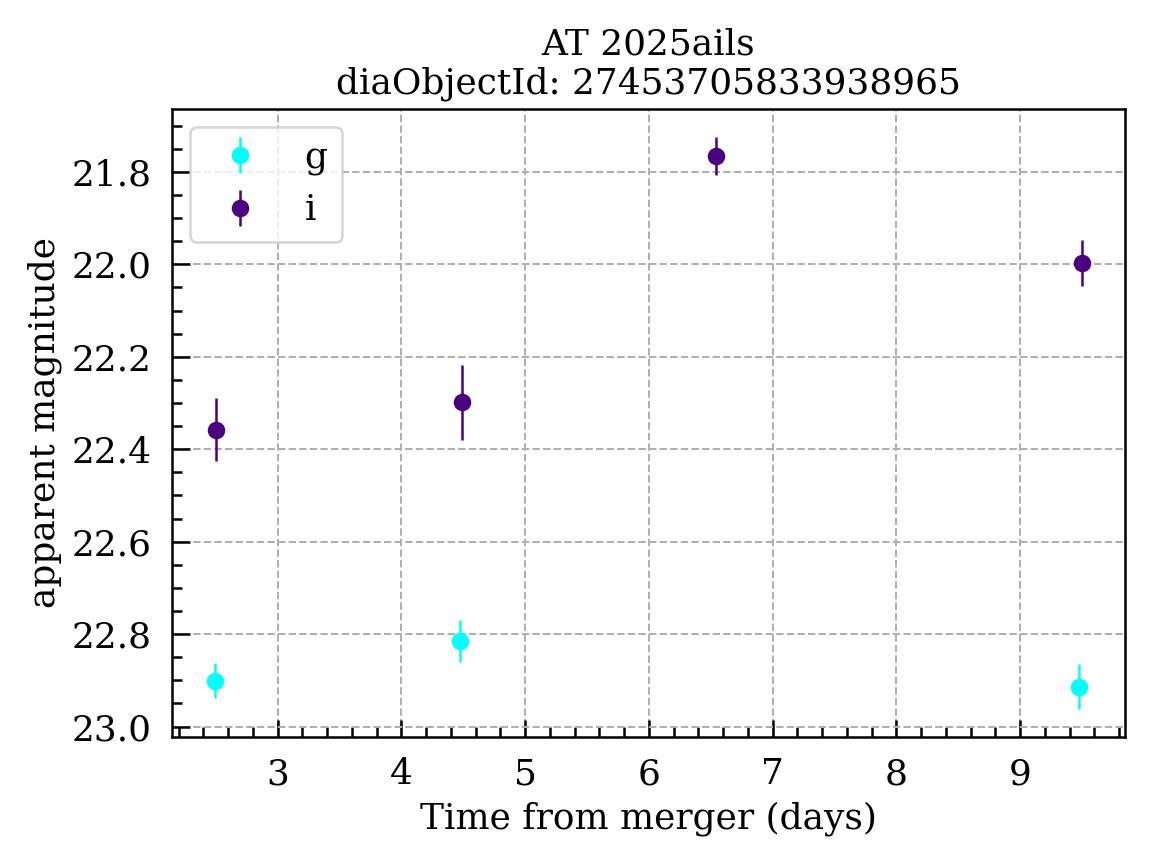}
    \caption{Lightcurves for the same four candidates shown in Figure~\ref{fig:decam_rubin_cutouts}. The figure headers show the \texttt{diaObjectId} and the coordinates of each transient. The photometry for each \texttt{diaObject} is calculated from the \texttt{psfFlux} values of each associated \texttt{diaSource}. Top panel (from left to right): KN-like candidates AT\,2025adin and AT\,2025ailp. Bottom panel (from left to right): SKN-like candidates AT\,2025admd and AT\,2025ails.}
    \label{fig:decam_rubin_lcs}
\end{figure*}

We display the cutouts and lightcurves for these four candidates in Figures~\ref{fig:decam_rubin_cutouts} and \ref{fig:decam_rubin_lcs}. The lightcurves displayed are updated to match our final set of quality cuts that exclude sources with $\texttt{reliability} <0.5$ and that have photometric quality flags in the measurement; hence some of the photometry points reported to TNS are omitted here, as they do not pass quality cuts.

Amongst all of the rejection criteria used, the photometric redshifts from LS DR10 were the most powerful in determining which candidates were too far to be consistent with the distance of S251112cm. More than half of the candidates were ruled out based on their host galaxy photometric redshift alone (see Sec.~\ref{subsec:photoz}).
Based on our analysis, there are no DECam-Rubin candidates that are compelling KN or stripped-envelope SNe that are spatially and temporally coincident with S251112cm.

\subsection{Candidates from the Rubin $-$ Rubin processing}
\begin{figure*}
   \centering
    \includegraphics[width=0.45\textwidth]{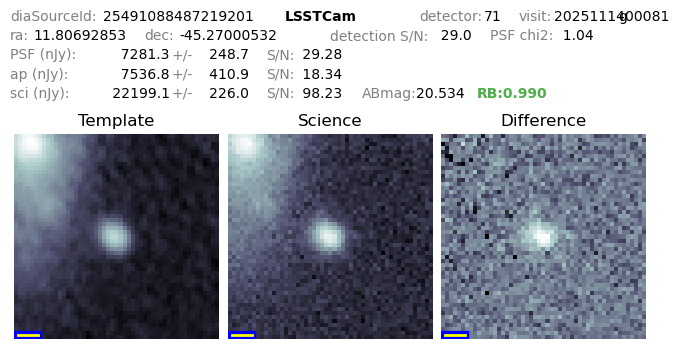}\includegraphics[width=0.45\textwidth]{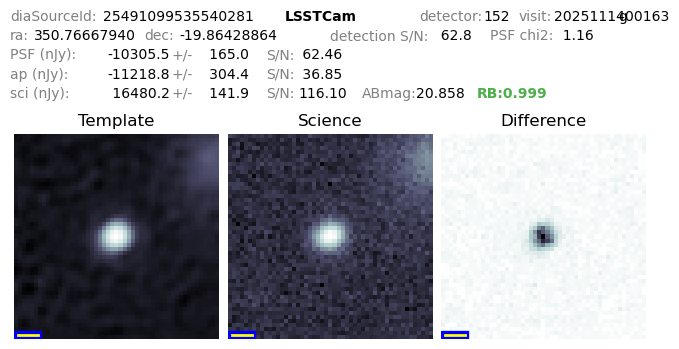}
    \includegraphics[width=0.45\textwidth]{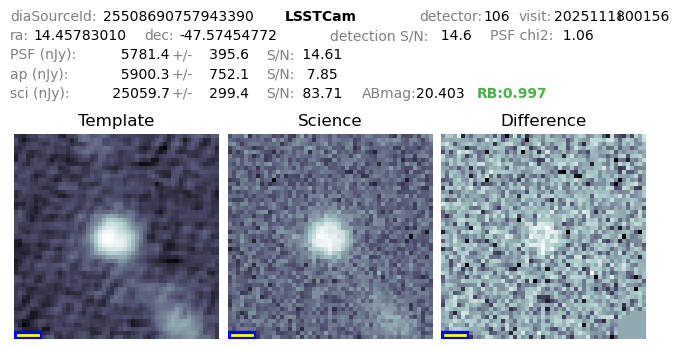}\includegraphics[width=0.45\textwidth]{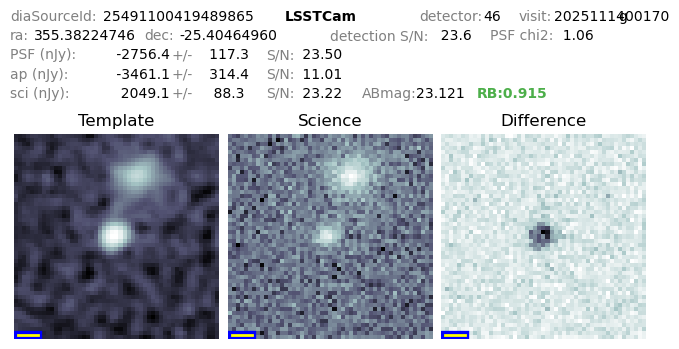}
    \includegraphics[width=0.45\textwidth]{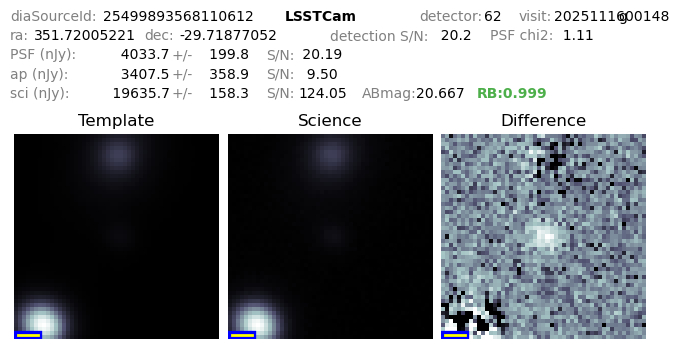}\includegraphics[width=0.45\textwidth]{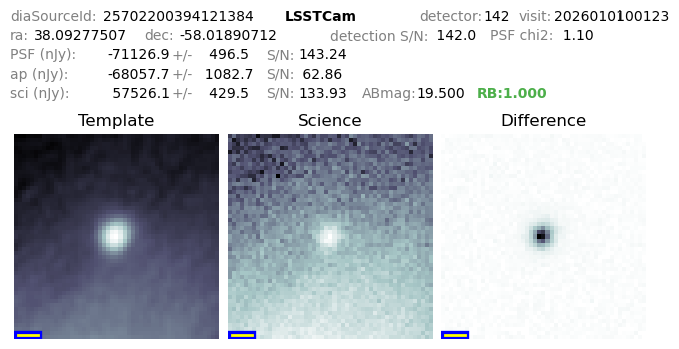}
    \includegraphics[width=0.45\textwidth]{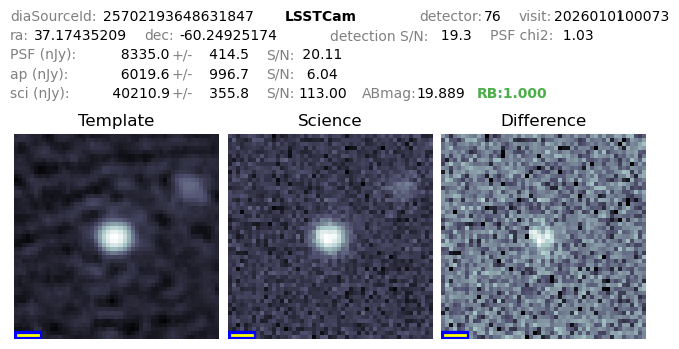}\includegraphics[width=0.45\textwidth]{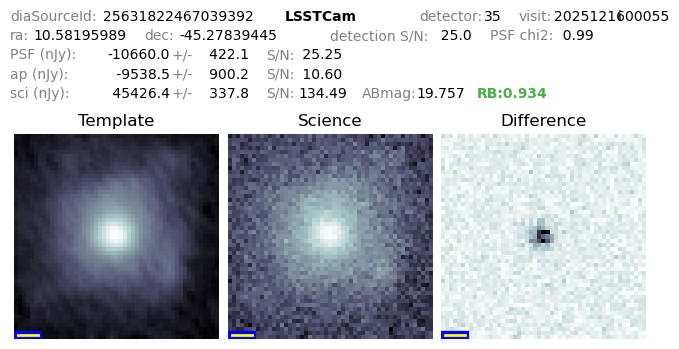}
    \includegraphics[width=0.45\textwidth]{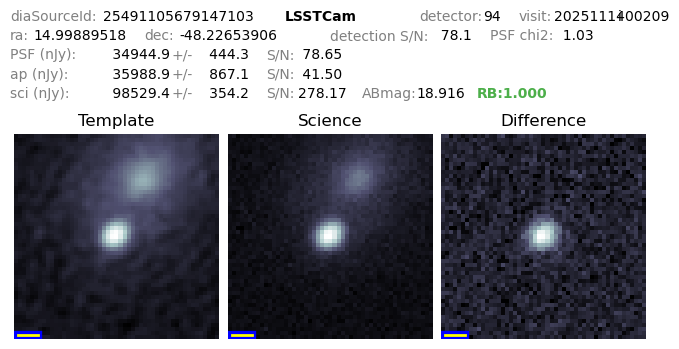}
    \caption{$g-$ and $i-$band cutout images (template, science, difference) of Rubin$-$Rubin image subtractions of all of the new and previously reported transient-like candidates found. (Left) From top to bottom: AT\,2025andz, AT\,2025anea, 	AT\,2025aawh, AT\,2025agaq, AT\,2025acnk. (Right) From top to bottom: AT\,2025adrb, AT\,2025aneb, SN\,2025zlz, AT\,2025abcj. Positive subtractions shown on the left panel, and negative subtractions on the right panel. The metadata displayed above each cutout contains the diaSourceId, visit ID, coordinates, fluxes, SNRs, and reliability scores for each detection.}
    \label{fig:rubin_rubin_cutouts}
\end{figure*}

Our archival search for candidates identified through Rubin$-$Rubin subtractions yielded a total of 9 new candidates passing visual inspection (previously not found in our DECam$-$Rubin search). We did not recover any of the DECam$-$Rubin candidates in our archival Rubin$-$Rubin search, likely due to the depth of the final Rubin images used to construct templates. For these candidates, we compute apparent AB magnitudes using the \texttt{scienceFlux}, rather than the difference image \texttt{psfFlux}, since many of the candidates have negative flux detections (i.e. \texttt{scienceFlux} is fainter than the \texttt{templateFlux}), as shown in Fig.~\ref{fig:rubin_rubin_cutouts}. None of the candidates exhibit KN-like, fast evolution. Amongst those, 6 candidates were previously reported by other surveys. AT\,2025agaq, AT\,2025acnk, and AT\,2025aawh were detected over a week before the merger, and are hence not associated counterparts. SN\,2025zlz is classified as a SN Ia within the localization volume, and is also therefore unassociated. AT\,2025abcj was previously reported by ATLAS, but our Rubin photometry shows significant variability in the late-time $i$-band lightcurve that is consistent with a flaring AGN. AT\,2025adrb was reported 2\,days after the S251112cm merger, and exhibits rising behavior both in BlackGEM photometry reported to TNS and in our Rubin photometry; however \citet{Hall2026adtq} rejects this object as an unrelated old SN-like object based on the DECam data.

In addition to these previously reported transients, we recover 3 new transients from the Rubin-Rubin search. AT\,2025andz exhibits moderate fading behavior up to 50\,days after the merger (1\,mag over $\sim$15 days) that is consistent with an old SN or a galactic cataclysmic variable. If extragalactic, its host galaxy LEDA 108526 has a spectroscopic redshift of z$=0.176$, outside of the localization volume. AT\,2025anea has nearly flat photometric evolution that is inconsistent with KN-like and SKN-like behavior. AT\,2025aneb appears to be rising in $g-$band, but only has two detections. It appears clearly offset from a small host galaxy that has no photometric redshift estimate in the Legacy Survey. If this is the galaxy host, then AT\,2025aneb is almost certainly too distant to be associated with S251112cm.

\begin{figure*}[t]
    \includegraphics[width=0.33\textwidth]{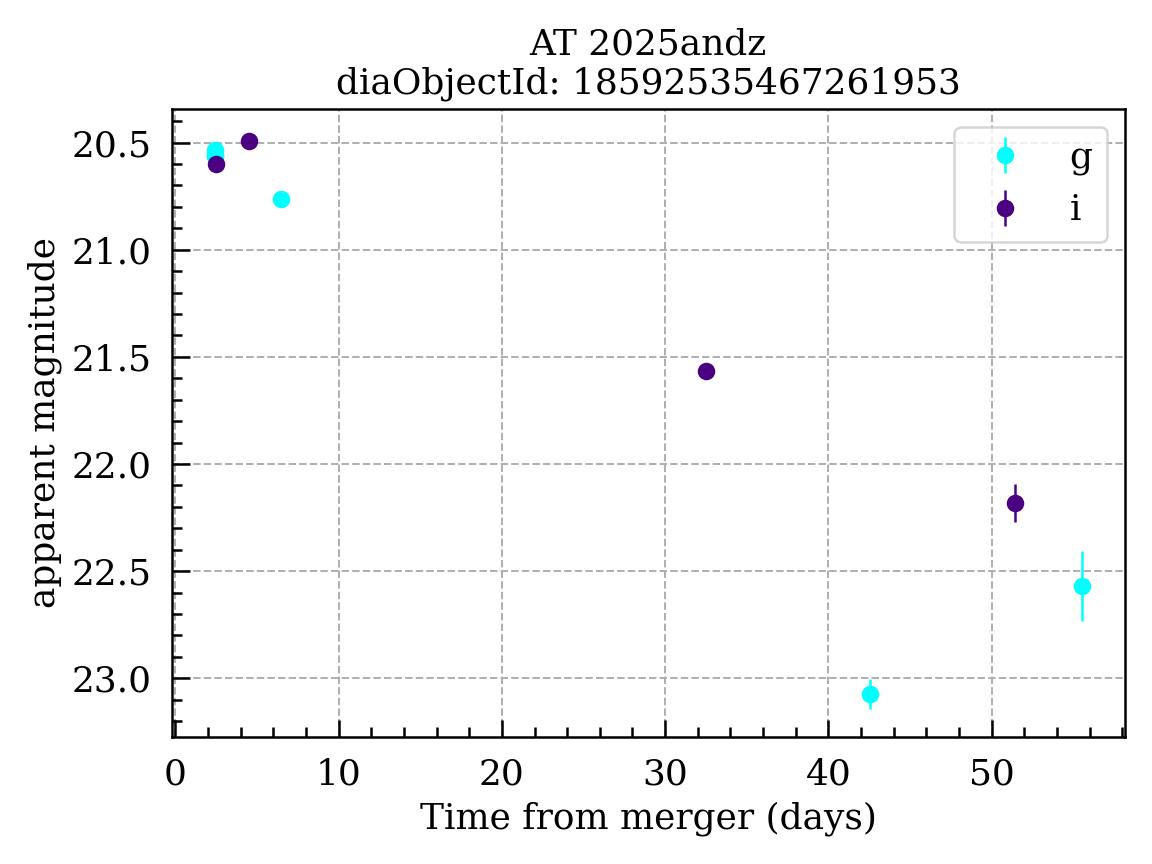}\includegraphics[width=0.33\textwidth]{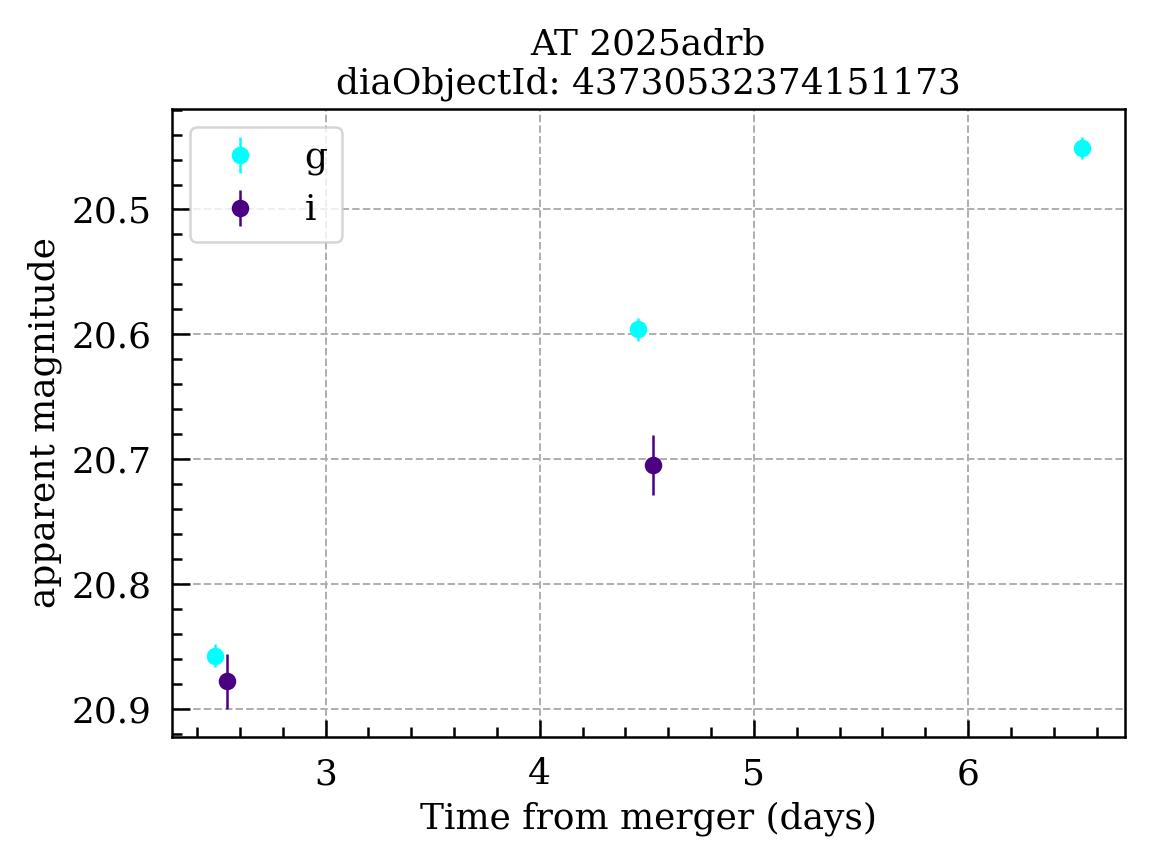}\includegraphics[width=0.33\textwidth]{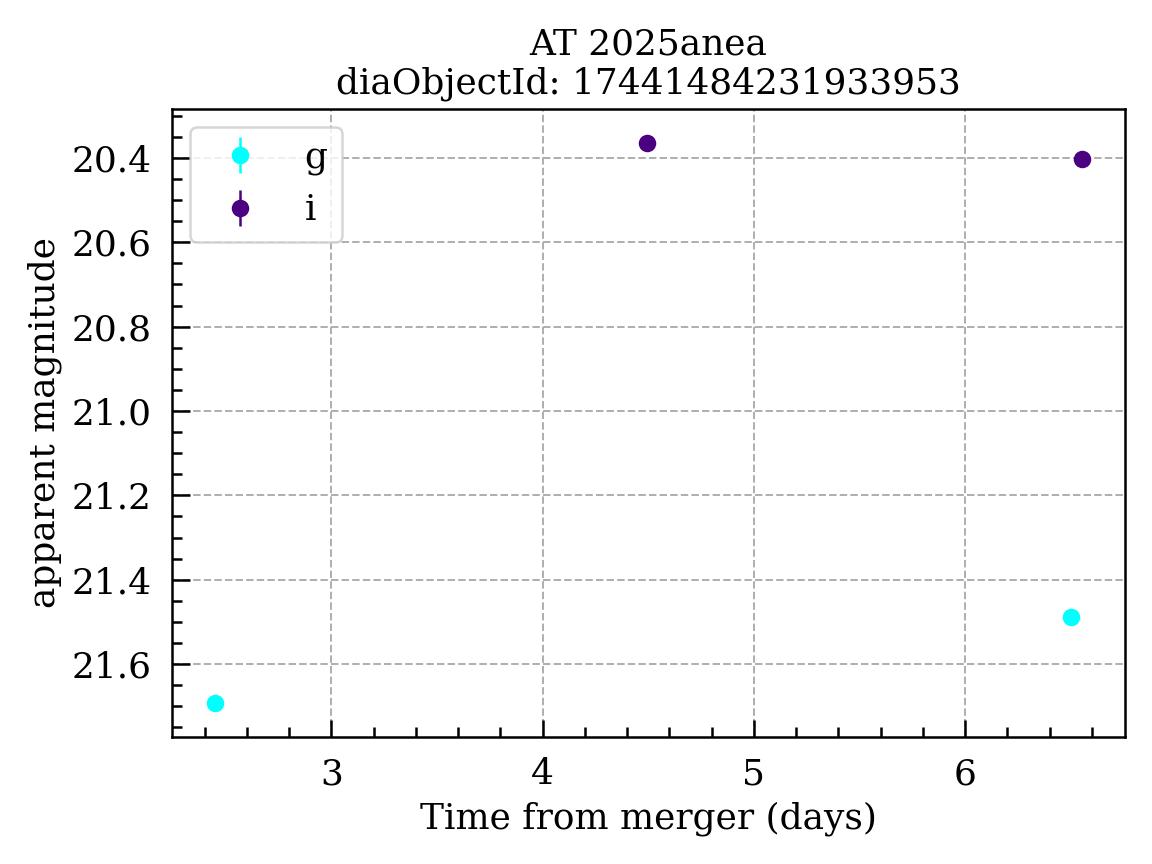}
    
    \includegraphics[width=0.33\textwidth]{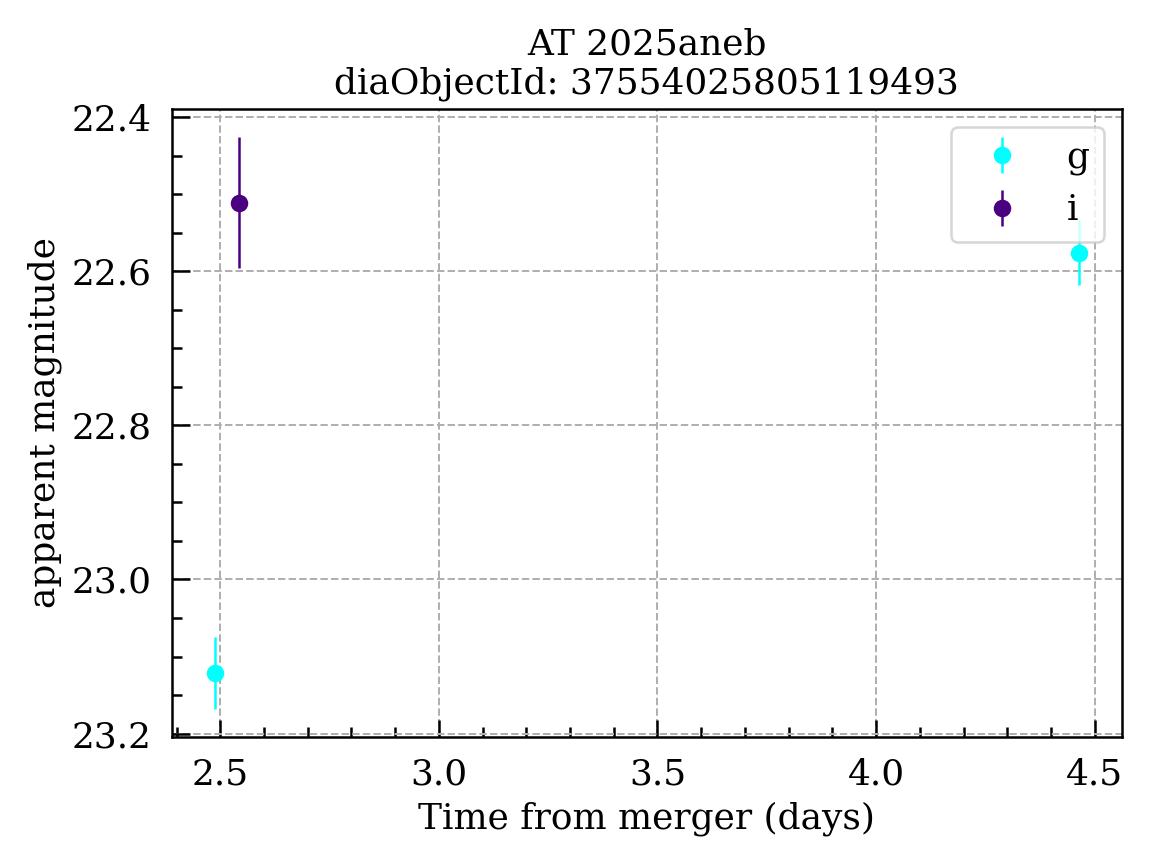}\includegraphics[width=0.33\textwidth]{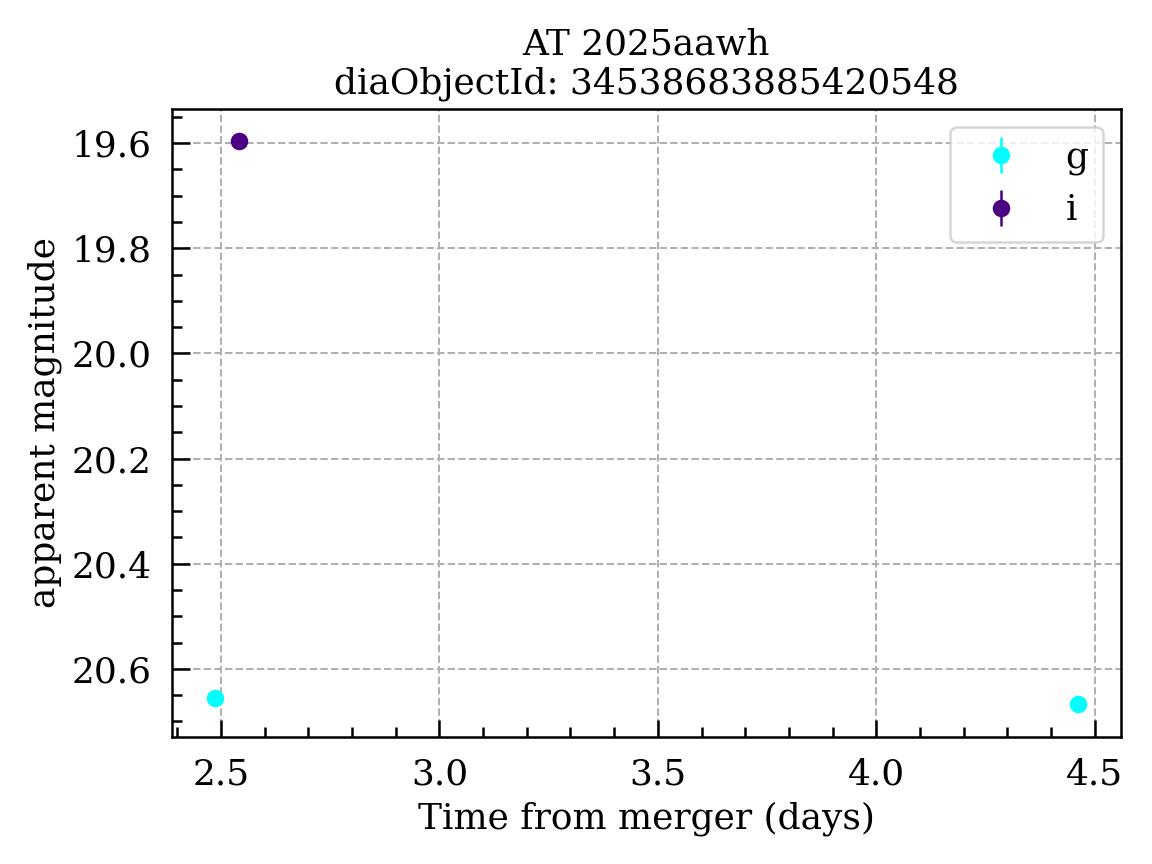}\includegraphics[width=0.33\textwidth]{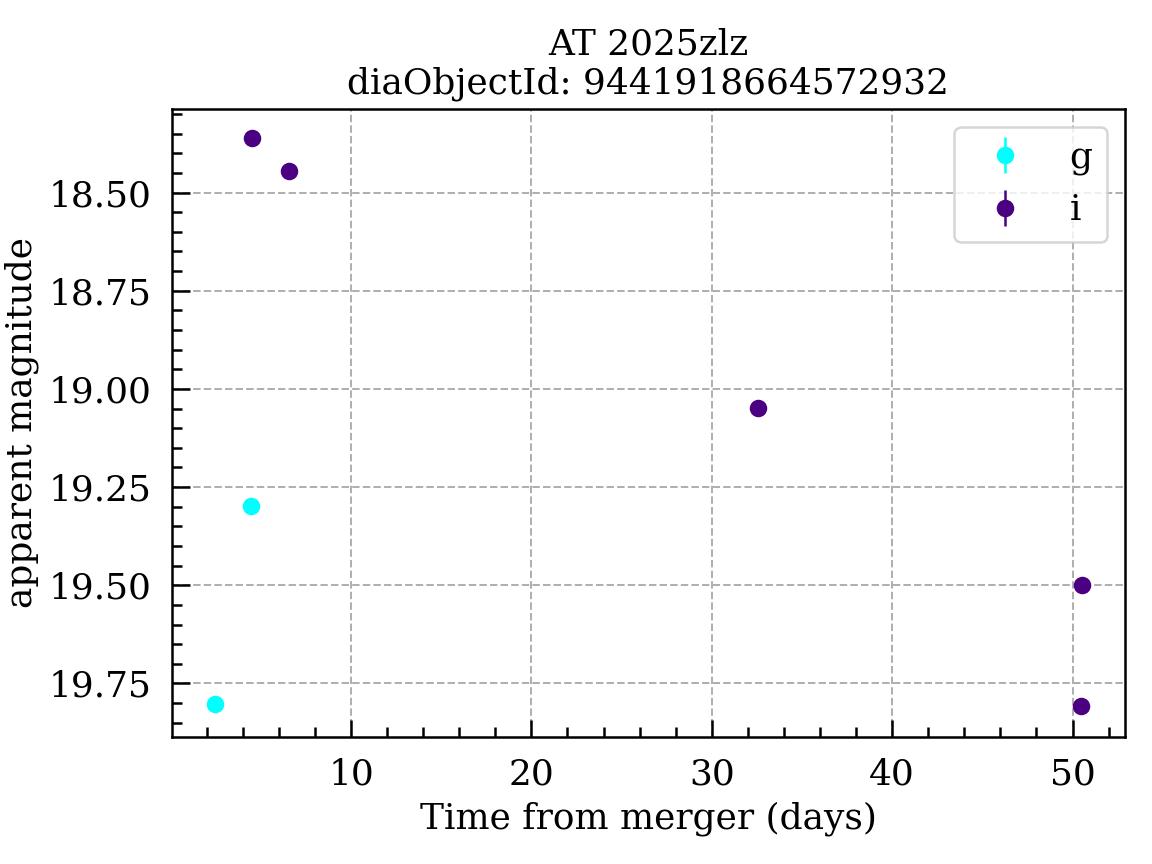}
    
    \includegraphics[width=0.33\textwidth]{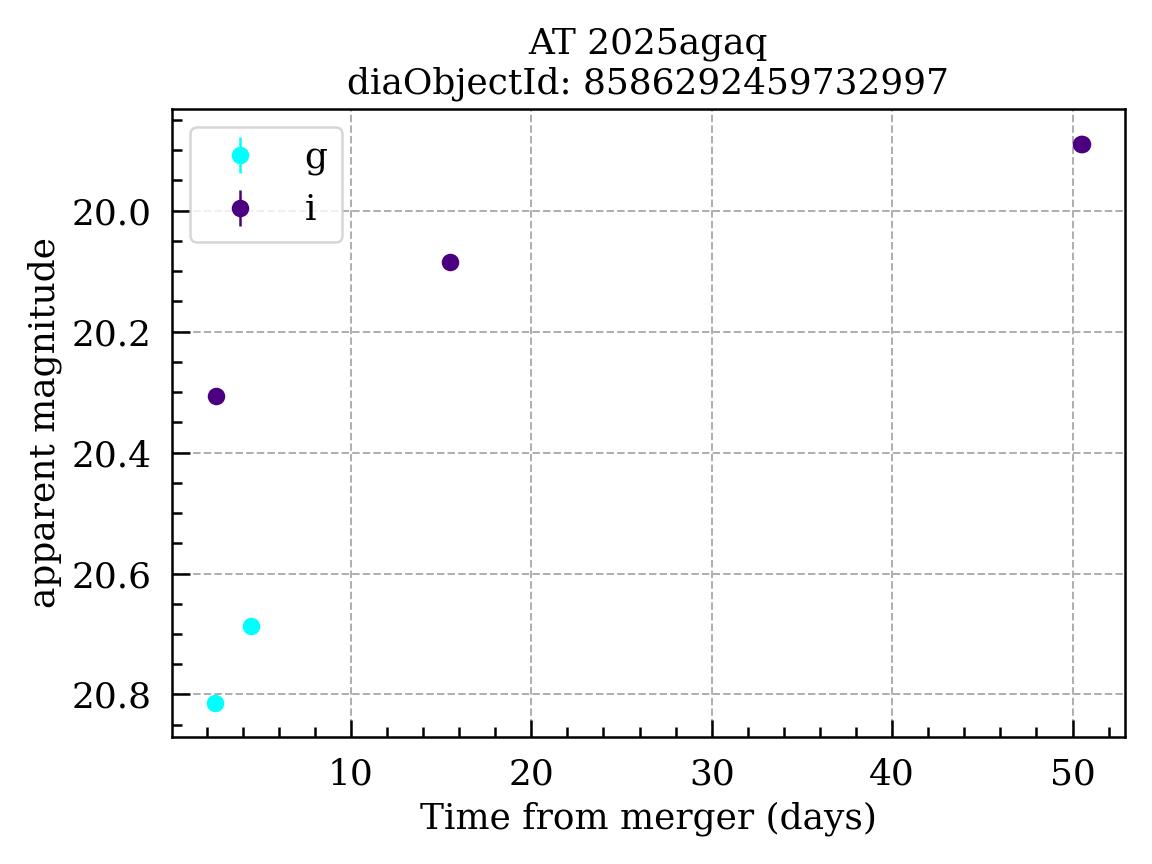}\includegraphics[width=0.33\textwidth]{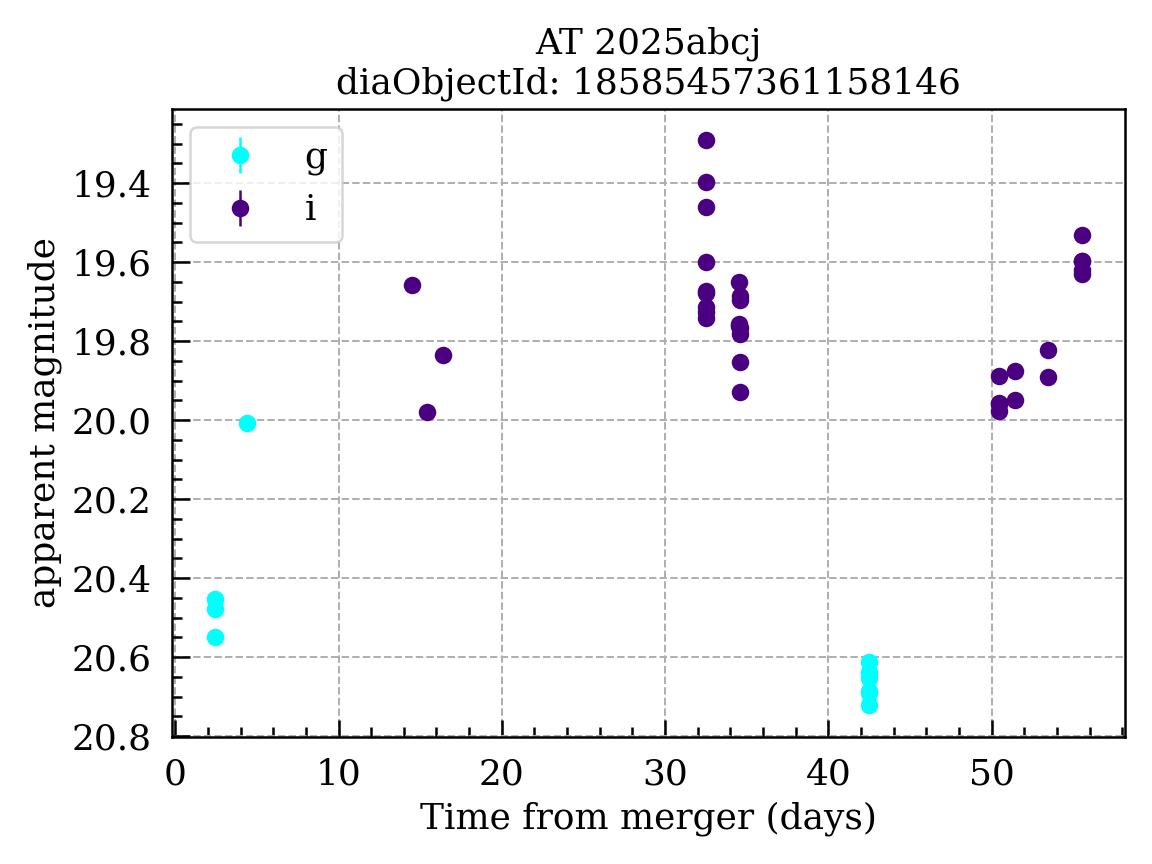}
    \includegraphics[width=0.33\textwidth]{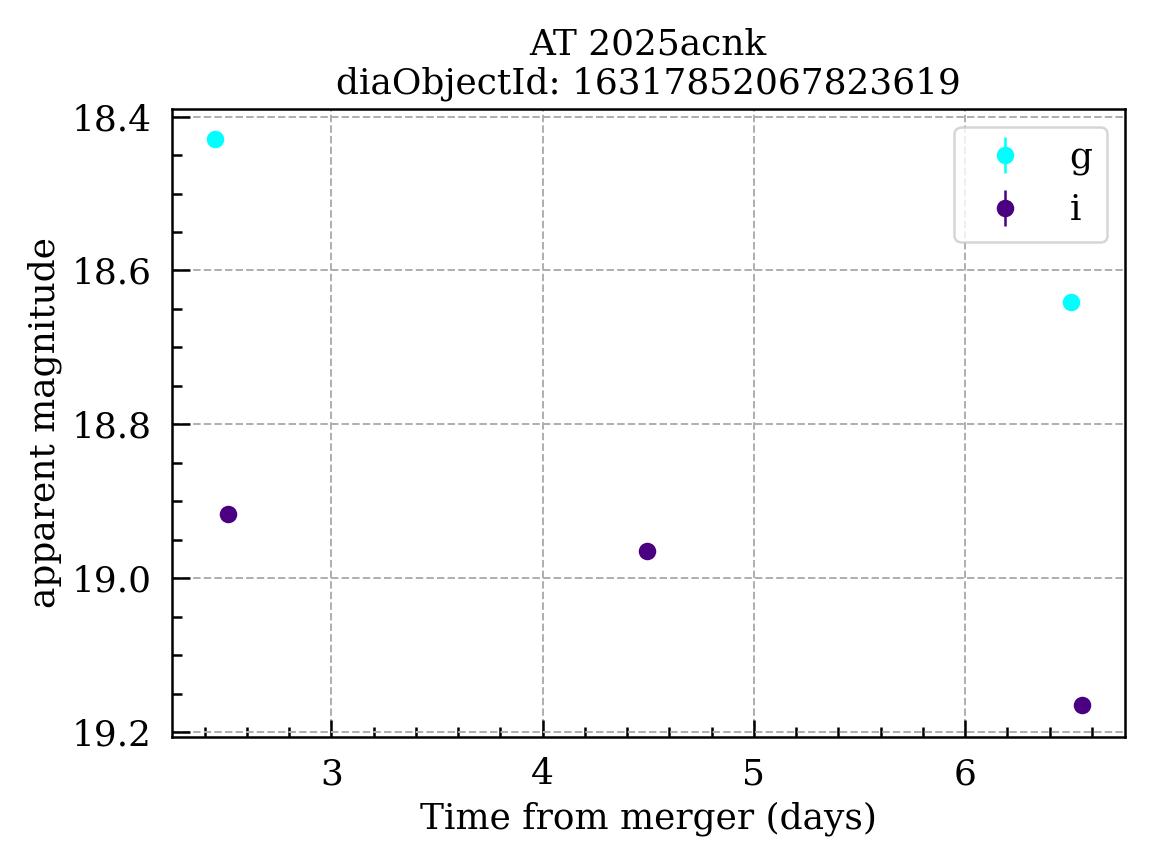}
    
    \caption{$g-$ and $i-$band lightcurves for all of the \texttt{diaObjects} identified through the Rubin$-$Rubin search that passed visual inspection checks.}
    \end{figure*}

\subsection{Candidates from ELAIS-S1 (EDP2)} \label{sec:elaiss}
We searched the EDP2 catalogs for any additional transients within the ELAIS-S1 field (the only Deep Drilling Field overlapping the S251112cm skymap, that produced alerts immediately after merger). We loaded the EDP2 catalog on the Rubin Science Platform using the Large Scale DataBase \citep[LSDB]{2025arXiv250102103C}. We filtered the alert stream in a similar fashion to the Rubin$-$Rubin and DECam$-$Rubin datasets by applying the same basic filtering criteria and stellar/AGN crossmatches to reject impostors. Consistent with our other searches, we rejected candidates that exhibited flat photometric evolution and were not detected over multiple nights. None of the candidates exhibited photometric evolution faster than 0.3 mags day$^{-1}$ (i.e., no Tier 1 candidates). This left us with 52 candidates. After crossmatching to the LS DR10 catalog, we found that all of the crossmatched galaxies, except one, have a 95\% lower limit on the photometric redshift of $>$0.04; however the $z-$band magnitudes of the hosts were all $> 21\,$mag, rendering the photo-z estimates less reliable. We did not investigate these objects further as they are likely too distant to be associated with S251112cm. The one remaining object that lacked a LS DR10 crossmatch has a spectroscopic redshift from NED at z$=0.176$, and is therefore unassociated with S251112cm.


\section{Discussion} \label{sec:discussion}
\subsection{Rubin's sensitivity to KNe in the S251112cm region} \label{sec:kn-models}
We first estimate Rubin's volumetric sensitivity to KNe (assuming a faint KN with $M_\mathrm{g,peak}\sim-15$), taking the deepest limit achieved on the first night of the search ($g=24.76$\,mag). By converting this distance modulus to a comoving distance, and converting the areal coverage achieved (Table~\ref{tab:obs_stats}) to steradians, we can compute the comoving volume out to which Rubin's search was sensitive to a faint KN. Rubin's volumetric sensitivity to KNe is $V\approx3.78 \times10^{7}\,\mathrm{Mpc}^{3}$. In O4/IR1, the sensitive volume of the GW detectors to BNS mergers assuming an Hanford-LIGO-Virgo GW detector configuration is 0.061 Gpc$^3$ or $6.1\times10^{7}\mathrm{Mpc}^{3}$ \footnote{\url{https://emfollow.docs.ligo.org/userguide/capabilities.html}}, which is 1.6$\times$ the volume probed by Rubin's counterpart search. 

Rubin's unprecedented depths also enable us to meaningfully constrain the allowed parameter space of KNe that could be associated with S251112cm within the observed region. To this end, we invoke the latest state-of-the-art KN models from the radiative transfer code \textsc{possis} \citep{Bulla2023} with ejecta parameters and ranges inspired by \citet{AnandPang2023, Ahumada2025}. Specifically, the \textsc{possis} model grid has the following parameter ranges: dynamical ejecta mass $M_{\rm dyn} = (0.001, 0.005, 0.01, 0.02)\,M_{\odot}$, mass-weighted average dynamical ejecta velocity $\bar{v}_{\rm dyn} = (0.12, 0.15, 0.20, 0.25)\,c$, mass-weighted average electron fraction of the dynamical ejecta $\bar{Y}_{e,\rm dyn} = (0.15, 0.20, 0.25, 0.30)$, wind ejecta mass $M_{\rm wind} = (0.01, 0.05, 0.09, 0.13)\,M_{\odot}$, mass-weighted average wind ejecta velocity $\bar{v}_{\rm wind} = (0.03, 0.05, 0.10, 0.15)\,c$, and the electron fraction of the wind ejecta $Y_{e,\rm wind} = (0.20, 0.30, 0.40)$.
These parameter combinations yield 3072 unique models, which span 11 viewing angles $\theta_{\rm obs}$ equally spaced in $\cos\theta_{\rm obs}$ from face-on ($\cos\theta_{\rm obs} = 1$) to edge-on ($\cos\theta_{\rm obs} = 0$), resulting in a total of $33{,}792$ simulated KNe.

\begin{figure*}
    \centering
    \includegraphics[width=0.5\textwidth]{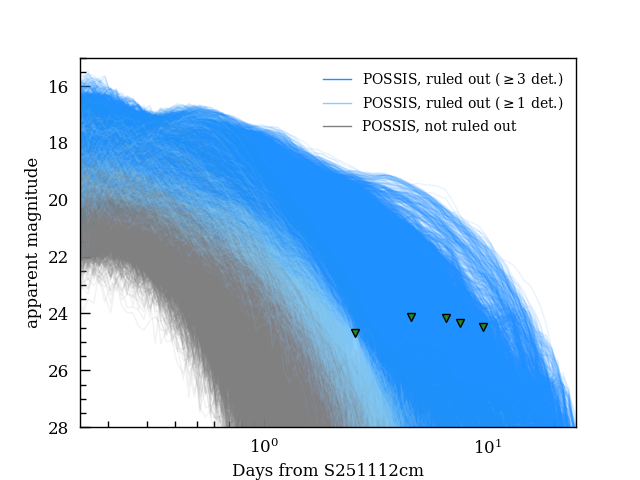}\includegraphics[width=0.5\textwidth]{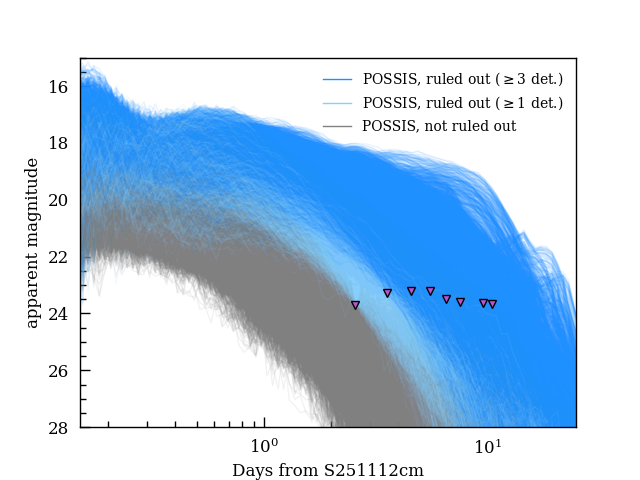}
    \caption{$g-$ (left) and $i-$band (right) upper limits (upside down triangles) from Rubin observations plotted against light curve models from the latest POSSIS BNS KN model grid \citep{Bulla2023, AnandPang2023, Ahumada2025}. Models that have been ruled out by our a single detection criteria are shown in light blue, models ruled out by at least three detections in two filters are shown in darker blue, while models that are still consistent with our upper limits are in grey. With one-detection (three-detection) criteria, we can rule out 79\% (45\%) of the KN model grid within the observed region.}
    \label{fig:kn_models_upperlim}
\end{figure*}

Based on our non-detection of KNe amongst the Rubin candidates, we can begin to rule out certain KN light curve models based on the \textsc{possis} predictions. With Rubin's upper limits from each night of observation (see Table~\ref{tab:obs_stats}) we can rule out 79\% of the 33792 kilonova lightcurves simulated with \textsc{possis} within the observed region, requiring a single upper limit deeper than the model in either $g-$ or $i-$band. In comparison, \citet{Hall2026adtq} finds that 68\% of POSSIS KN models from the same grid are ruled out by DECam observations, while 42\% of the grid is ruled out by ZTF observations, in both cases requiring at least one upper limit in any filter to be deeper than the lightcurve model. Alternatively, requiring a more realistic detection criteria that matches our actual candidate selection criteria (i.e. a minimum of three detections in two filters), we can rule out 45\% of the KN model grid in the observed region. Our Rubin limits in comparison to the ruled out (blue) and allowed (grey) models are shown in Figure~\ref{fig:kn_models_upperlim}. Though Rubin's $i-$band limits on the first night ($i\sim23.72$\,mag) are a magnitude shallower than the $g-$band limits ($g\sim24.76$), the $i-$band provides stronger constraints on the KN models. As evidenced by the figure, the delay between merger and the median epoch of Rubin's first observations is $\approx2.5$\,days. Although Rubin contributed the deepest observational limits during its S251112cm search, a KN counterpart peaking at fainter than $g\sim20\,m_\mathrm{AB}$, may have been missed by Rubin, due to the 2.5\,day time delay.

Combining the constraints on KN models described above with the sky coverage obtained (39\%), we can rule out 31\% (18\%) of the KN models with single (multi-) detection criteria. We then translate our constraints on the \textsc{possis} KN lightcurves to constraints on the KN ejecta properties shown in Fig.~\ref{fig:corner-plot-possis}. As expected, Rubin observations are most sensitive to the brightest and most long-lasting KN models in the grid. Specifically, a larger fraction of KNe with high disk wind ejecta masses ($M_\mathrm{ej,wind} \sim 0.13$) are ruled out. Our Rubin observations, which spanned several nights of follow-up, can also rule out more slowly-evolving models ($v_\mathrm{ej,wind} \lesssim 0.05$c) that would result in faint, but long-lasting KN emission. Models with larger electron fractions ($Y_\mathrm{e, wind} \gtrsim 0.3$) / lower opacities tend to be brighter but more rapidly evolving, and hence easier to rule out during the first couple of Rubin epochs. Given the strong viewing-angle dependence of KN models, our constraints on ejecta parameters become more stringent for more polar viewing angles compared to the equatorial viewing angles.

\begin{figure*}
    \centering
    \includegraphics[width=0.5\textwidth]{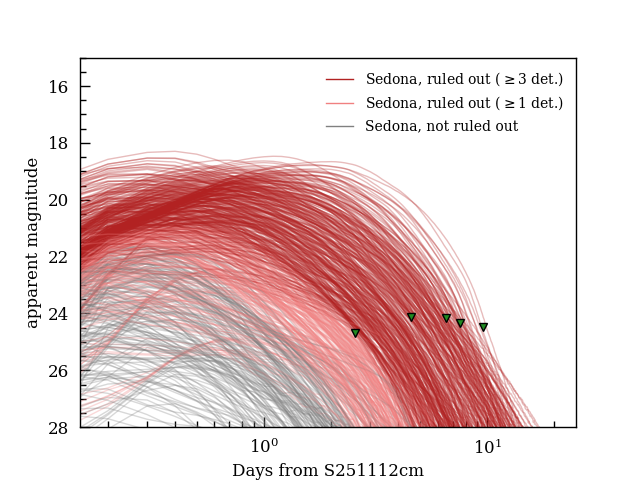}\includegraphics[width=0.5\textwidth]{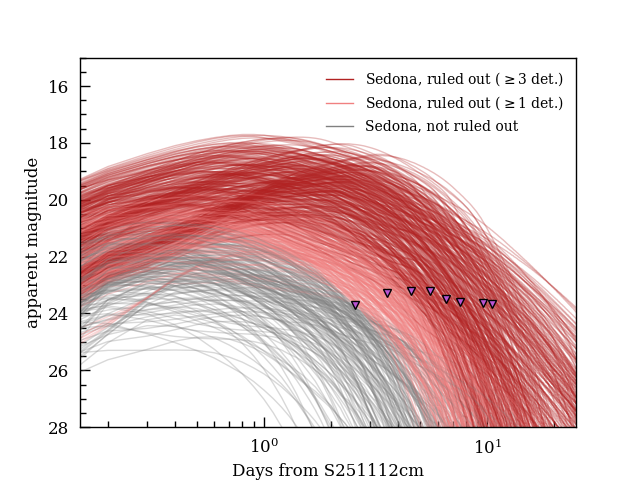}
    \caption{Comparison of our Rubin upper limits in the $g-$ (left) and $i-$bands (right) (upside down triangles) with quasi-nonlocal thermodynamic equilibrium (QNLTE) KN models from the \texttt{Sedona} model grid \citep{Kasen2013, Brethauer2026}. Models that have been ruled out by our a single detection criteria are shown in light red, models ruled out by at least two detections in three filters are shown in darker red, while models that are still consistent with our upper limits are in grey. With one-detection (three-detection) criteria, we can rule out 75\% (47\%) of the KN model grid within the observed region.}
    \label{fig:sedona_models_upperlim}
\end{figure*}

We conducted a similar comparison to the quasi-nonlocal thermodynamic equilibrium (QNLTE) KN models from the \texttt{Sedona} model grid \citep{Brethauer2026}. The model grid has the following ejecta parameters and grid steps: outer power law index of the density profile, $n=(6, 10)$, lanthanide fraction, $X_\mathrm{lan}=(10^{-9}, 0.0001, 0.001, 0.003, 0.01, 0.03, 0.1)$, total ejecta mass, $M_\mathrm{ej}$=(0.001, 0.003, 0.005, 0.007, 0.01, 0.02, 0.03, 0.04, 0.05, 0.06, 0.07, 0.1) $M_\odot$, and ejecta velocity, $V_\mathrm{ej}=(0.05, 0.1, 0.2, 0.3)c$. First, we compare our upper limits to the model grid (Fig.~\ref{fig:sedona_models_upperlim}). Our Rubin observations during the campaign can rule out 75\% (47\%) of the model grid within the observed region, given a one-detection (three-detection) criteria. The percentage of models ruled out is remarkably consistent between the \texttt{Sedona} grid and the \texttt{POSSIS} grid. 

For the \texttt{Sedona} grid, our observations place stronger constraints (Fig.~\ref{fig:corner-plot-sedona}): we can rule out all KN models with $X_\mathrm{lan} \leq 0.003$ and $M_\mathrm{ej}>0.03\,\mathrm{M}_\odot$, within the observed region. In general, our observations disfavor low lanthanide fractions, high total ejecta masses, and low velocities. 

\subsection{Rubin's capabilities for kilonova recovery}
To truly probe Rubin's capabilities, we create an ``ideal'' scenario where Rubin is able to begin observations as soon as the skymap is accessible. Using \texttt{rubin-sim}\footnote{\url{https://rubin-sim.lsst.io/}}, we simulate realistic Rubin ToO observations within the skymap of S251112cm with a strategy of one epoch of $g-$ and $i-$band observations over the 90\% localization region for nights 0, 2, 4, and 6 of follow-up, which we refer to as our \textit{on-sky} strategy. We compare the simulated observing plan with the standard ToO observing strategies devised based on the LSST science Rubin ToO 2024 community recommendations \citep{Andreoni2024rubin}. The strategy is devised using one 30 second scan in $g-$ and $i-$band on night zero, and nightly 120 second scans in $g-$ and $i-$band on nights 1-3. This is referred to as the \textit{silver} strategy. We also simulate an observing response using the observing strategy executed on-sky, which we refer to as our \textit{on-sky sim}. A notable difference between the \textit{on-sky} strategy and the \textit{on-sky sim} is that the \textit{on-sky sim} started on 2025-11-12, without the 2.5\,d delay that occurred during the executed observations.


We show the results of these simulations in Table~\ref{tab:sim-coverage}. Across each simulation, the median depths are remarkably consistent, reflecting the exquisite sensitivity of Rubin Observatory. The cumulative localization probability coverage is notably higher than the achieved on-sky performance, owing to no constraint on the total time of observation per night, as discussed in Section \ref{sec:ToO_obs}. We emphasize the importance of the adept and flexible ToO response, which obtained a higher cumulative localization probability compared to the standard \textit{silver} ToO strategy.

\begin{table*}[]
\centering
\begin{tabular}{lccc}
                      & Cumulative Localization  & 90\% Area          & Median $5\sigma$ Nightly Coadded Depth     \\ 
                      & Probability Covered [\%] & Covered [$\deg^2$] & Across 90\% Localization Region [mag]           \\ \hline \hline
On-sky strategy, 70\% & 63.42                    & 962.68             & u:24.05 g:25.83 r:24.12 i:24.85 z:23.34 \\ \hline
Silver strategy, 70\% & 56.43                    & 860.08             & u:24.05 g:25.83 r:24.12 i:24.85 z:23.34 \\ \hline
On-sky strategy, 90\% & 64.48                    & 995.76             & u:23.99 g:25.32 r:24.29 i:24.50 z:23.63 \\ \hline
Silver strategy, 90\% & 51.24                    & 850.06             & u:23.89 g:25.79 r:24.18 i:24.43 z:24.05
\end{tabular}
\caption{Simulated cumulative localization probability and 90\% area coverage, separated by the observing strategy type and localization region targeted. 90\% area covered includes any band, including non-ToO observing strategy bands, and does not account for losses due to chip gaps.}
\label{tab:sim-coverage}
\end{table*}

\begin{figure*}
    \centering
    \includegraphics[width=0.85\textwidth]{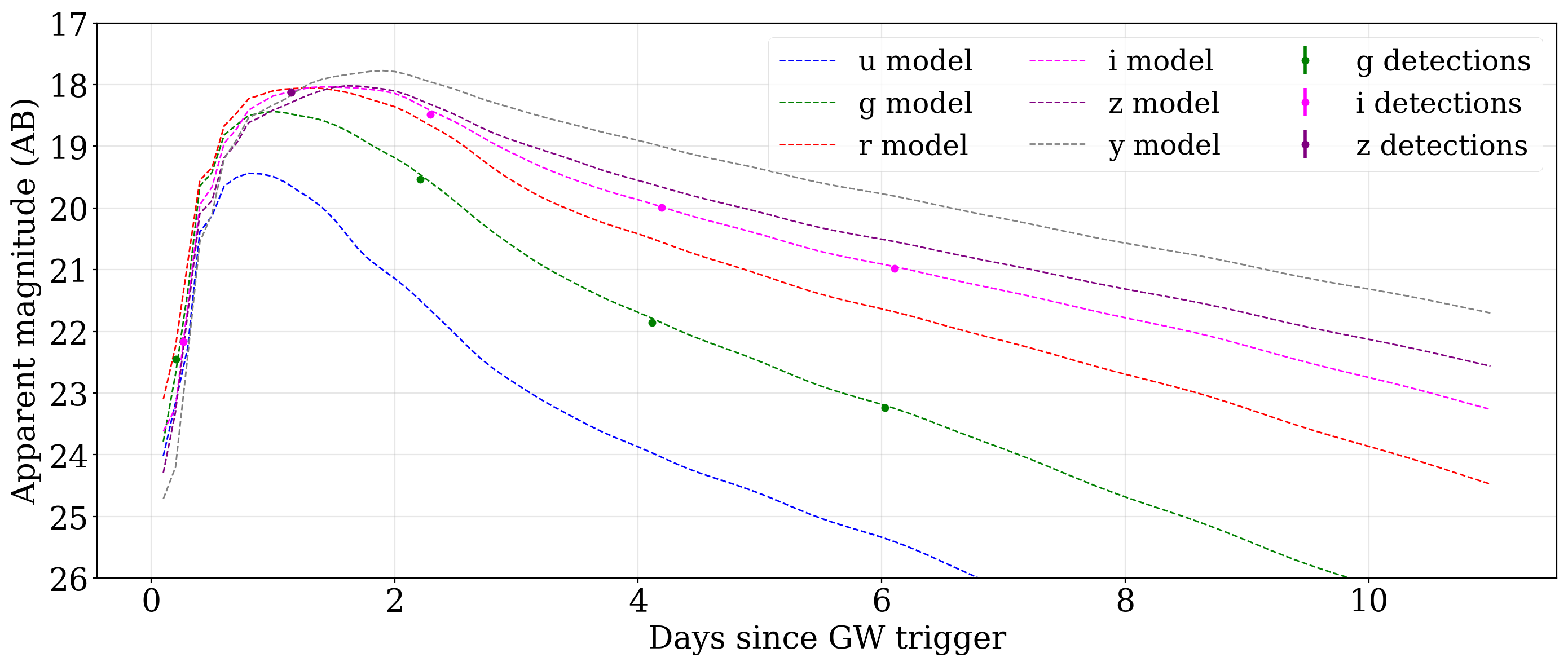}\\
    \vspace{-0.42cm}
    \includegraphics[width=0.85\textwidth]{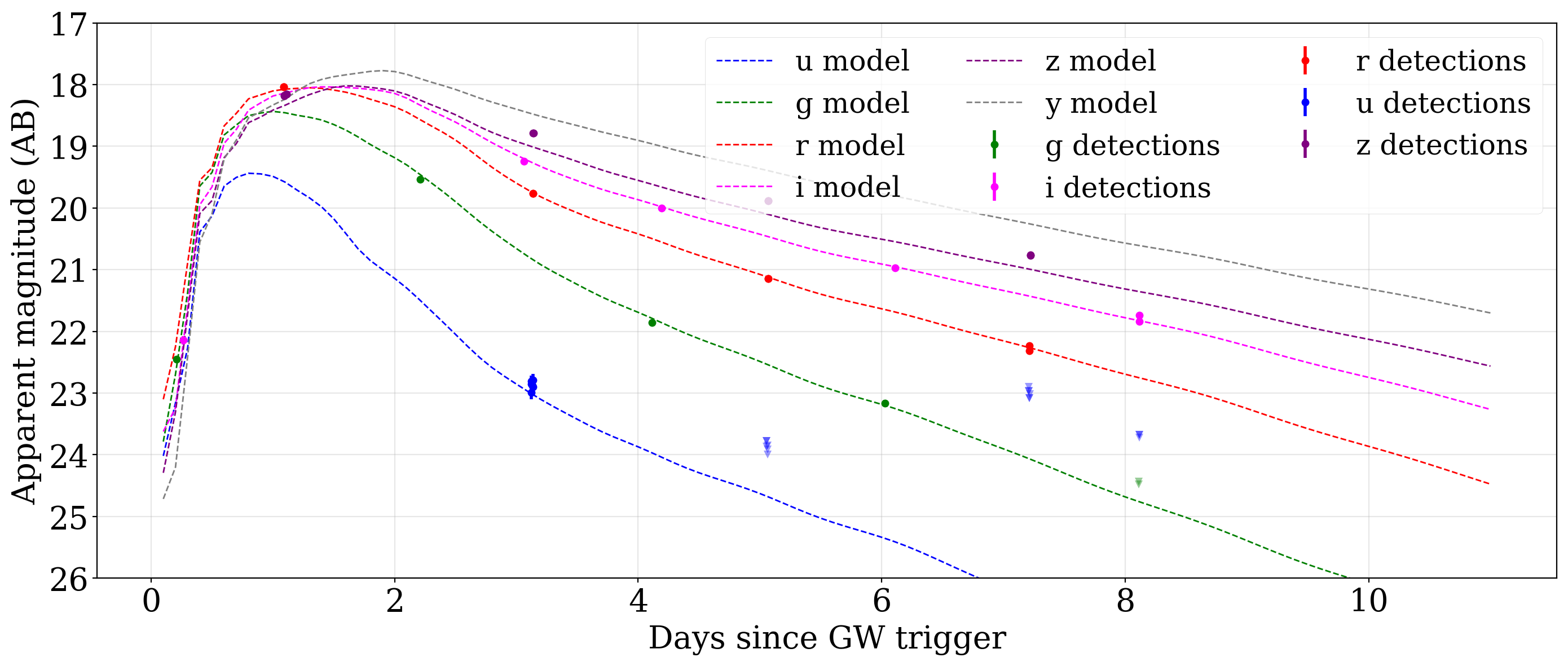}
    \caption{Simulated detections of an injected KN lightcurve based on a realistic simulation of our Rubin observing strategy with \texttt{rubin-sim}. We employ the same \textit{on-sky} \emph{g}+\emph{i} observing strategy for the simulated ToO, targeting nights 0, 2, 4, and 6 after the merger, but this time without a 2.5\,d delay between the GW merger time and Rubin's first observations, and targeting the full 90\% credible region.
    We use \texttt{NMMA} and \texttt{redback} to simulate a \textsc{possis} KN from a BNS merger with component masses of $m_1=m_2=1.4M_{\odot}$ and spins of $\chi_1=\chi_2=0.0$ at a distance of 93\,Mpc. (top) Recovered lightcurve injected within the highest 10\% probability region in the Southern Hemisphere. (bottom) Recovered lightcurve injected within ELAIS-S1 deep drilling field.}
    \label{fig:injected-kn-lc}
\end{figure*}

To test the sensitivity of our \textit{on-sky} strategy to kilonovae, we injected a KN within the highest 10\% probability region accessible to Rubin (in the Southern Hemisphere), corresponding to the coordinates RA$=6.763^\circ$, Dec$=-38.196^\circ$, and at the position RA$=9.45^\circ$, Dec=$-44^\circ$, corresponding to the ELAIS-S1 DDF, which overlaps the localization of S251112cm. Given the dearth of KN lightcurve models from subsolar mass mergers, we simulate a bright KN from a binary neutron star merger with the component masses $m_1=m_2=1.4\mathrm{M}_{\odot}$ and spins $\chi_1$=$\chi_2$=0.0. To convert the component masses and spins to ejecta properties, we use the Nuclear Multi-messenger Astronomy framework \citep{Rose2026} applying fitting formulae defined in \citet{Dietrich2020} and references therein. Then we pass these ejecta parameters to \texttt{Redback} \citep{Sarin2024} to generate a \textsc{possis} \citep{Bulla2019} KN model lightcurve in the Rubin bandpasses. Rubin detections are simulated using LightcurveLynx \citep{Dai2026} according to the simulated Rubin coverage (described above) from \texttt{rubin-sim}. To assess kilonova recovery, we only consider the \textit{on-sky sim} that targets the 90\% credible region (rather than the 70\% region we targeted in reality). The resulting model lightcurves, along with the simulated Rubin detections, for both injection positions, are shown in Figure~\ref{fig:injected-kn-lc}.

Within the highest 10\% probability region, our simulated observations detect the KN between 0-6 days of the merger in both $g-$ and $i-$bands, with its first detection prior to peak light. The KN recovery is a direct demonstration of the effectiveness of our executed observing strategy for S251112cm. Within the DDF, we are able to successfully recover the multi-band lightcurve of the injected KN for up to 8 days after the GW trigger, beyond the duration of the simulated ToO strategy. If a bright KN (or SKN) associated with S251112cm occurred within the DDF, its rapidly fading lightcurve should have been detected between nights 3-7 following the merger. However, as described in Sec.~\ref{sec:elaiss}, no compelling counterpart candidates were found within the DDF. Our exercise demonstrates the potential to uncover faint and fast-fading transients in DDFs during Rubin ToO campaigns. Furthermore, we show that prompt observations with Rubin as soon as the skymap is accessible can result in faint detections or deep upper limits mere \emph{hours} after the GW merger both inside and outside the DDF; as shown in Fig.~\ref{fig:injected-kn-lc}, the Rubin observations catch the KN rising in both the $g-$ and $i-$bands.

\subsection{Rubin's sensitivity to kilonova-like candidates in the alert stream}

\begin{figure*}
    \centering
    \includegraphics[width=0.5\textwidth]{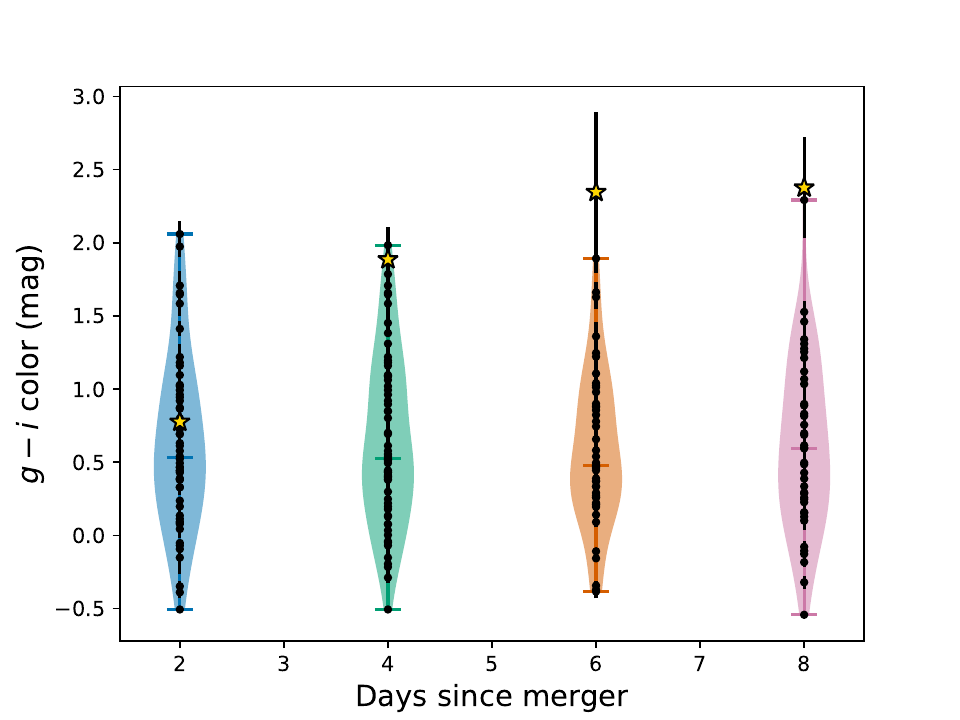}\includegraphics[width=0.5\textwidth]{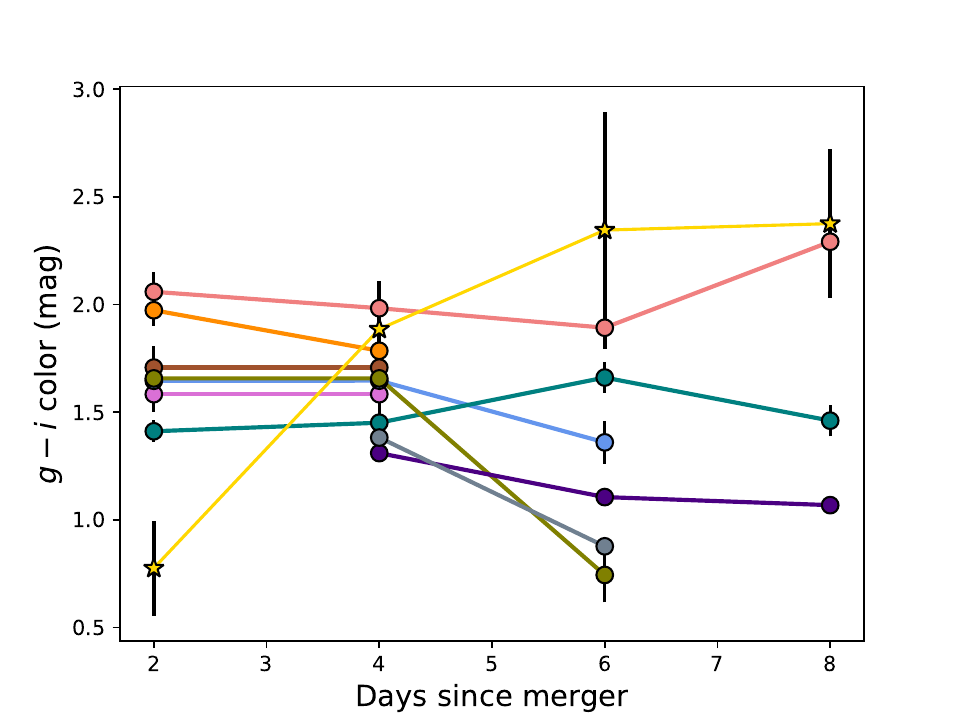}
    \caption{(Left) Violin plots showing the distribution of measured $g-i$ for each of the Rubin-detected candidates, corrected for galactic extinction, during each observation epoch, starting from the first Rubin observations, 2025-11-14 ($\sim$2.5 days after the merger). The median color over all epochs is $g-i\,\approx0.6$. The stars and triangles mark the measured $g-i$ colors and uncertainties respectively, of AT2017gfo, from the data compilation from \citet{Coughlin2018b}. Though many of our candidates are redder than AT2017gfo on Night 2, only 3 candidates are redder than AT2017gfo by Night 4. (Right) Color evolution of candidates exhibiting an extinction-corrected color of $g-i > 1.3$ four days after the merger. Compared to the Rubin candidates with comparable $g-i$ colors, AT\,2017gfo shows the largest color gradient, with $\delta(g-i)\sim1\,$mag between nights 2 and 4 of the merger, and by night 6, it is redder than all of the other candidates. The other candidates exhibit little-to-no change in $g-i$ color during the first couple of nights of the observing campaign.}
    \label{fig:gi_color}
\end{figure*}

To understand the effectiveness of our proposed filter strategy in distinguishing KNe from impostors, we measure the extinction-corrected $g-i$ colors of all of the candidates passing our filtering criteria from both searches and compare them to the observed colors of GW170817. The violin plots in Figure \ref{fig:gi_color} show the distribution of candidate colors. Rubin's $i-$band sensitivity reveals many candidates that appear redder than GW170817 during the first epoch (2 days after merger). However, by day 4, GW170817 exhibits redder $g-i$ colors than 98\% of the vetted candidates. We further examine the color evolution of candidates whose colors are similar to GW170817 4 days after the merger (any object with $g-i > 1.3$ mag). The candidates belonging to this red subset show little to no change in their $g-i$ colors over the course of the campaign. In contrast, GW170817's lightcurve dramatically reddens between days 2-4 after merger, with $\delta(g-i) \sim 1$\,mag. By night 6, GW170817's colors are redder than all of the detected candidates, within the errorbars. Rubin's $g-i$ observing strategy during future follow-up campaigns of poorly localized SSM and BNS mergers can successfully identify a rapidly reddening counterpart candidate amongst a large pool of other red KN impostors. We recommend continued observations extending to at least four days after merger for maximum distinguishing power. 

\section{Conclusions}
In this paper, we present the first comprehensive analysis of a ToO campaign with Rubin. Our observational campaign highlighted Rubin's powerful ToO capabilities: Rubin tiled over 800 deg$^2$ in less than 3\,hours during the observations, reaching a median depth of $g > 24$\,mag in 30\,s exposures. LVK's volumetric sensitivity to BNS mergers was 1.6$\times$ Rubin's volumetric search sensitivity to faint ($M\approx-15$\,mag) KNe in the S251112cm region. We successfully performed custom image processing on this large dataset using DECam and Rubin templates, and through systematic filtering, reduced the large volume of alerts (several millions) to $\sim$80 candidates, which were disseminated to the community. We find no compelling KN or SKN-like counterpart candidates in the observed region, after checking for spatial and temporal coincidence. While our observations were sensitive to 45-79\% of KN models within the observed region (depending on the minimum detection criteria), it is possible that a KN outside the observed region was missed or a KN in the observed region was never recovered in our filtering, because it was only detected once. Through the analysis of the candidate colors, we demonstrate that our $g-i$ strategy is effective in selecting reddened candidates in the alert stream. Furthermore, we show that Rubin's 30\,s single-visit depth is sufficient for KN searches at the distance of S251112cm. Our S251112cm follow-up campaign has also motivated the inclusion of subsolar mass merger candidate triggers in the Rubin ToO follow-up program in the near future (Margutti et al. 2026, in prep.).

The next GW observing run, IR1, is expected to begin in mid-January 2027. However, severe winter storms in Chile resulted in LSST having to halt survey operations, hindering a critical period of template-building before IR1. During this upcoming Rubin template-starved period, external templates from DECam will be adopted for image subtraction over the next few months \citep{RTN-011}. Our analysis demonstrates that DECam$-$Rubin subtractions is an effective way to identify faint transients with Rubin. Furthermore, we show that by adopting a tiered filtering approach, it is possible to rule out the vast majority of \diaobjs within the GW localization region, despite the fact that DECam$-$Rubin suffers more from artifact contamination due to differences between the Rubin science images and DECam templates. Our Rubin$-$Rubin image processing and candidate vetting recovered a completely different set of final candidates, most of which were $<\,22\,$mag. This highlights the need for redundancy to ensure a thorough transient search campaign. Given the dearth of existing Rubin templates, and the fact that DECam templates are comparable to LSST single-visit depth, deeper co-added ToO exposures to detect KNe associated with distant GW events during IR1 cannot be processed normally through the Alert Production pipeline (only alerts from single-visit images will be detected). We demonstrate that performing image subtraction using the last science epoch with Rubin as a template is feasible for transient detection, provided that there is a dedicated compute allocation that gives priority to image processing tasks related to time-sensitive ToO analysis on the USDF.

In the LSST and IR1 era, we emphasize that automated triggering on high-significance GW events or quick decision-making by the Rubin ToO advisory board upon event receipt will be crucial for rapid counterpart identification in the alert stream and timely follow-up. As mentioned in Sec.~\ref{sec:elaiss}, without the 2.5\,d delay to start observations, Rubin may have been able to detect a KN in the region \emph{before} its peak light, or rule out nearly all of the parameter space probed by KN models in the case of a non-detection. The alerts from the next Rubin GW follow-up will be immediately publicly available through the LSST alert brokers, allowing for rapid filtering, large-scale crossmatching, and cross-survey analyses that will bolster the chances of secure counterpart identification. We recommend that basic community filters be developed via the LSST alert brokers that are designed to identify extragalactic transients that are spatially and temporally consistent with the GW event and have no history prior to the GW event. Such public filters will accelerate the identification of the most promising Rubin counterpart candidates for global follow-up campaigns, increasing the chances of discovering the next gravitational-wave counterpart with Rubin.

\begin{acknowledgments}
S.~A. was supported by an LSST-DA Catalyst Fellowship during the completion of this work; this publication was thus partially made possible through the support of Grant 62192 from the John Templeton Foundation to LSST-DA. S.~A. also gratefully acknowledges support from Stanford University, the United States Department of Energy, and a generous grant from Fred Kavli and The Kavli Foundation.
This material is based upon work supported by the University of Delaware Graduate College through the Unidel Distinguished Graduate Scholar Award. Any opinions, findings, and conclusions or recommendations expressed in this material are those of the author(s).
T.A.C. thanks the LSST-DA Data Science Fellowship Program, which is funded by LSST-DA, the Brinson Foundation, the WoodNext Foundation, and the Research Corporation for Science Advancement Foundation; her participation in the program has benefited this work.
S.F. was partially supported by National Natural Science Foundation of China (NSFC) under Grant No.12547104 and acknowledges partial support from DOE Contract DE-AC02-76SF00515.
M.W.C. acknowledges support from the National Science Foundation with
grant numbers PHY-2117997, PHY-2409481, and OAC-2609004.
M.~B. acknowledges the Department of Physics and Earth Science of the University of Ferrara for the financial support through the FIRD 2025 grant

This research uses services or data provided by the Rubin Science Platform at NSF-DOE Vera C. Rubin Observatory, which is jointly funded by the U.S. National Science Foundation and the U.S. Department of Energy, Office of Science.
This work used the resources of the Rubin US Data Facility hosted by the SLAC Shared Science Data Facility (S3DF) at SLAC National Accelerator Laboratory, funded by Department of Energy under Contract No. DE-AC02-76SF00515.
This material is based upon work supported in part by the National Science Foundation through Cooperative Agreements AST-1258333 and AST-2241526 and Cooperative Support Agreements AST-1202910 and 2211468 managed by the Association of Universities for Research in Astronomy (AURA), and the Department of Energy under Contract No. DE-AC02-76SF00515 with the SLAC National Accelerator Laboratory managed by Stanford University. Additional Rubin Observatory funding comes from private donations, grants to universities, and in-kind support from LSST-DA Institutional Members.
This document was prepared by the Rubin ToO team using the resources of the Fermi National Accelerator Laboratory (Fermilab), a U.S. Department of Energy, Office of Science, Office of High Energy Physics HEP User Facility. Fermilab is managed by Fermi Forward Discovery Group, LLC, acting under Contract No. 89243024CSC000002.
\end{acknowledgments}

\clearpage

\bibliographystyle{aasjournal}
\bibliography{references}





%
\facilities{Rubin:Simonyi (LSSTCam), Rubin:USDAC}

\software{LSST Science Pipelines \citep{rubin_pipelines}, astropy \citep{2013A&A...558A..33A,2018AJ....156..123A,2022ApJ...935..167A}, pandas, astrodatalab}


\appendix

\section{Comparison of Rubin$-$Rubin with DECam$-$Rubin image processing} \label{sec:decam_rubin_pilot}

Here we discuss a one-to-one comparison between the Rubin-Rubin and DECam$-$Rubin image subtractions to understand the false positive rate and determine which set of templates to use with the DP2 reprocessed Rubin science images to detect alerts and obtain photometry. We conducted a pilot image processing run of the DP2 reprocessed Rubin images using a) DECam templates constructed using our custom DECam templates task and b) a Rubin templates comprising the final set of images taking during our observing campaign, from 2025-11-21 and 2025-11-22.  The pilot runs were limited to a $\sim$30 sq. deg. region within the localization of S251112cm, to facilitate one-to-one comparisons between Rubin-Rubin and DECam-Rubin subtractions.

\begin{figure}
    \centering
    \includegraphics[width=0.5\textwidth]{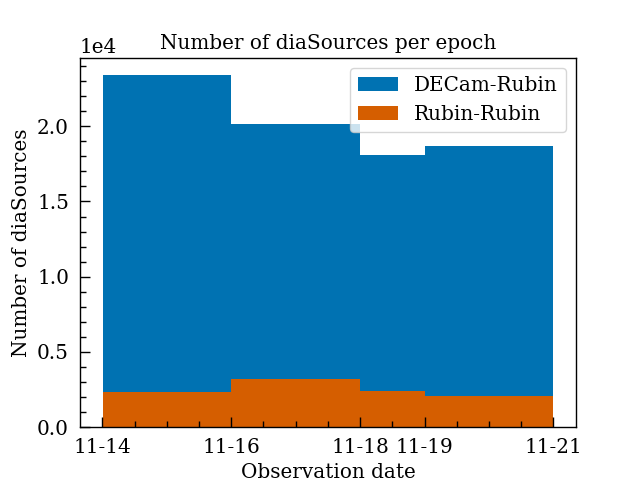}\includegraphics[width=0.5\textwidth]{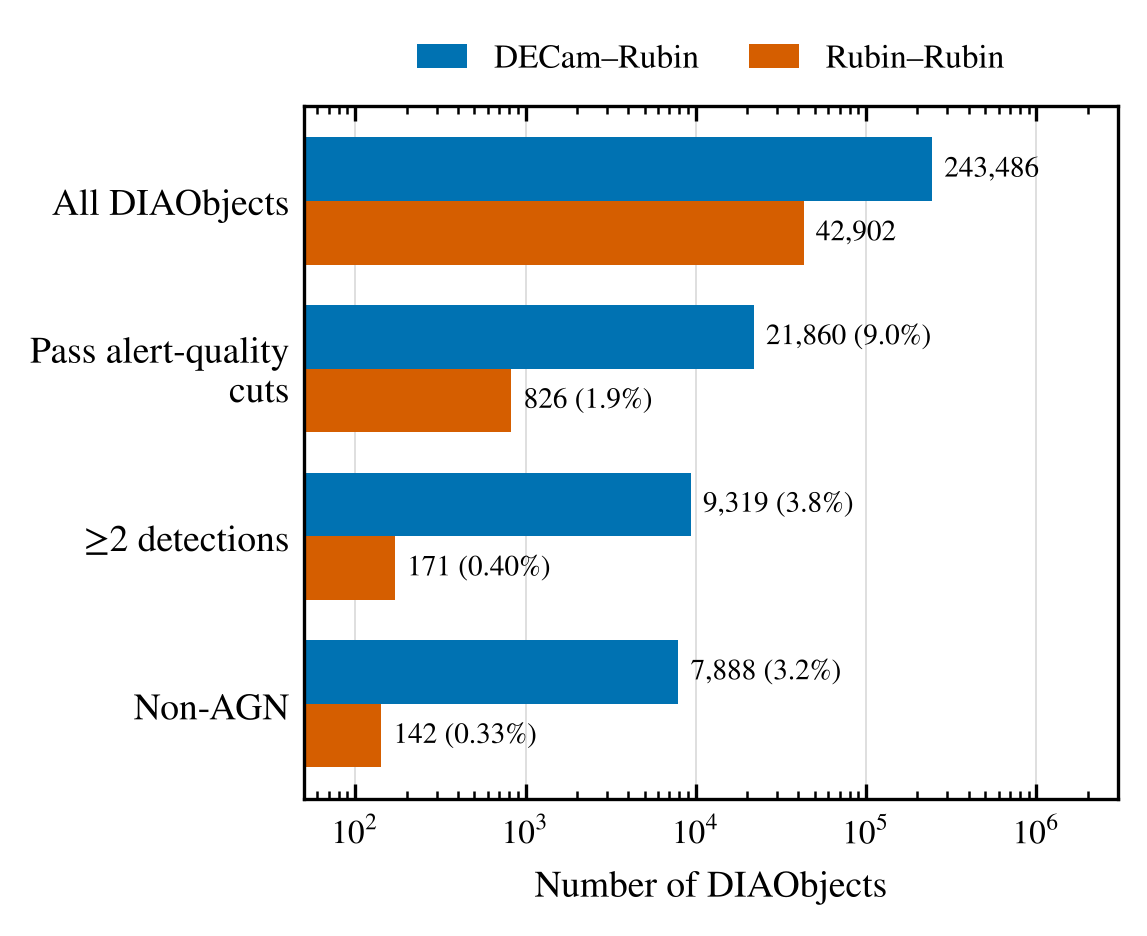}
    \caption{(left) Direct comparison of the the number of \diasrcs found in the DECam$-$Rubin and Rubin$-$Rubin pilot image processing runs, over each night of the campaign. (right) }
    \label{fig:dia_srcs_per_visit}
\end{figure}

Compared to the Rubin-Rubin subtractions for the same field, the DECam-Rubin subtractions yielded 8-12$\times$ more alerts (i.e. \diasrcs) depending on the observation epoch (see Fig.~\ref{fig:dia_srcs_per_visit}). Visual inspection of a subset of the images showed that the Rubin-Rubin subtractions leave cleaner residuals around the subtracted source, resulting in fewer false positive sources detected. This in part motivated our decision to proceed with Rubin$-$Rubin image subtraction in our archival search for additional candidates within the skymap of S251112cm.

In Figure~\ref{fig:dia_srcs_per_visit} we also show a one-to-one comparison between the numbers of \diaobjs from the pilot DECam$-$Rubin and Rubin$-$Rubin image subtraction runs after each filtering step. All of the filtering criteria are identical, except that in the Rubin$-$Rubin case, we do not reject candidates that have negative fluxes (i.e. \texttt{isNegative}$=$True), since in many cases transient flux is present in the Rubin template epoch. In the pilot epoch, there are six times more \diaobjs detected in the DECam$-$Rubin dataset compared to Rubin$-$Rubin. However, only a small fraction (1.9\%) of Rubin$-$Rubin \diaobjs pass basic alert quality cuts, compared to 9.0\% of DECam$-$Rubin \diaobjs. After all of the filtering steps, a few thousand candidates remain in the DECam$-$Rubin dataset, compared to $\sim$150 Rubin$-$Rubin candidates. While many of these objects likely arise from DECam template artifacts that remain unmitigated by our filtering criteria, more astrophysical transient candidates were found in our DECam$-$Rubin subtractions (compared to Rubin$-$Rubin), likely due to the increased depth of the DECam templates used as compared to the last epochs of Rubin imaging, which were used as the templates. We note that our basic filtering cuts depends on a reliability score metric that was trained with Rubin alerts from Rubin templates \citep{AceroCuellar2026, DMTN-337}; updated reliability scores specific to DECam$-$Rubin subtractions could significantly help with artifact mitigation. This preliminary comparison can shed some insights onto how many more transient-like candidates are likely to be detected with DECam$-$Rubin image subtractions during IR1.

\section{Total Rubin coverage within the S251112cm skymap}

\begin{figure*}
    \includegraphics[width=\textwidth]{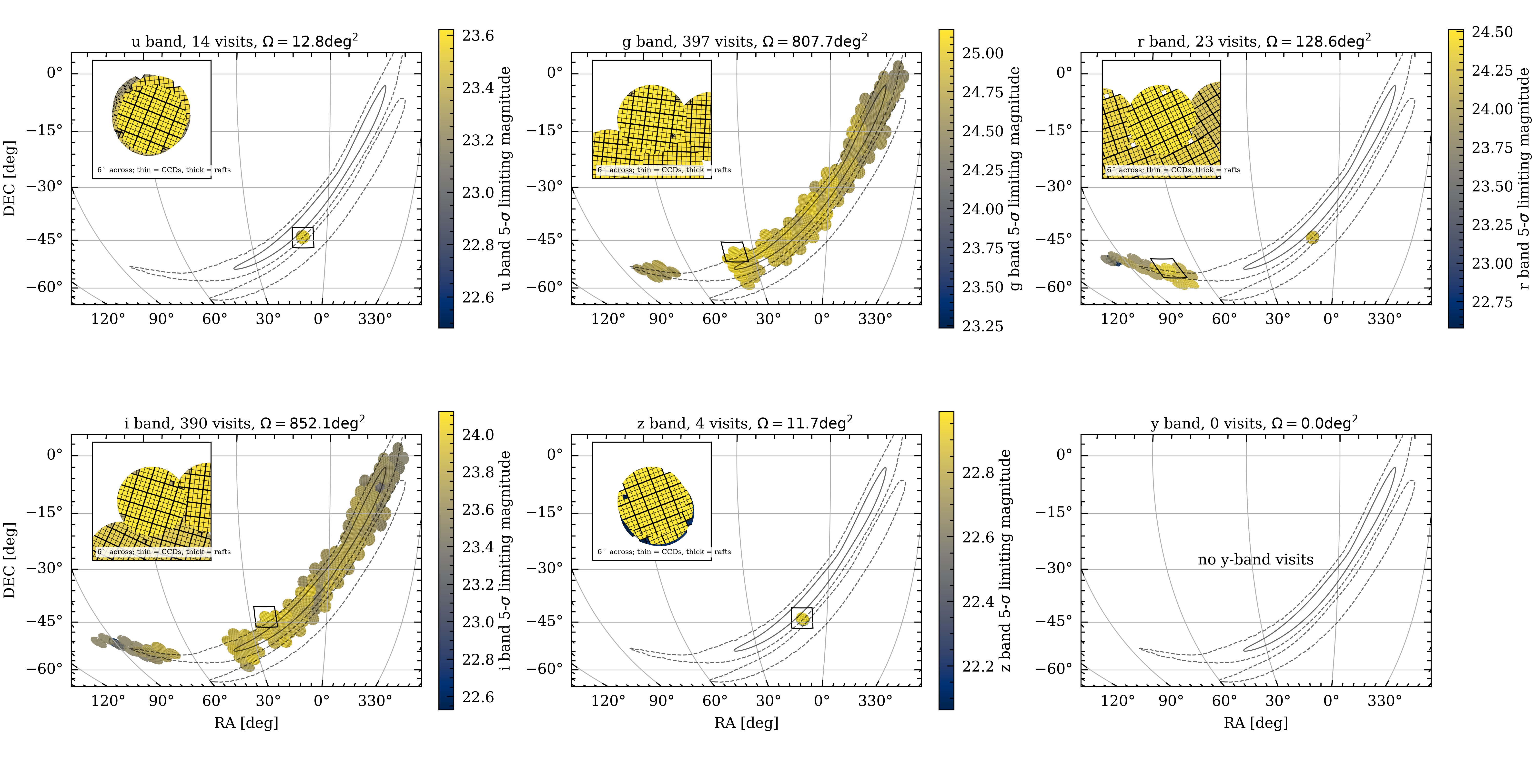}
    \caption{Figures showing the best single-visit depth per filter as a function of RA and Dec, overlapping the skymap of S251112cm. The observations are described in Sec.~\ref{sec:ToO_obs}.}
\label{fig:rubin_coverage_ugrizy}
\end{figure*}

In Figure~\ref{fig:rubin_coverage_ugrizy}, we show the full Rubin coverage per band, including the total areal coverage, number of visits, and best single-visit depth over the entire observational campaign. The $g-$ and $i-$bands correspond to the executed ToO strategy, while $urz-$band coverage resulted from seredipitous coverage of portions of the skymap by Rubin during its early operations phase. Further details regarding the executed observations can be found in Sec.~\ref{sec:ToO_obs}.

\section{Parameter constraints for the \textsc{possis} kilonova model}

\begin{figure*}
    \centering
    \includegraphics[width=\textwidth]{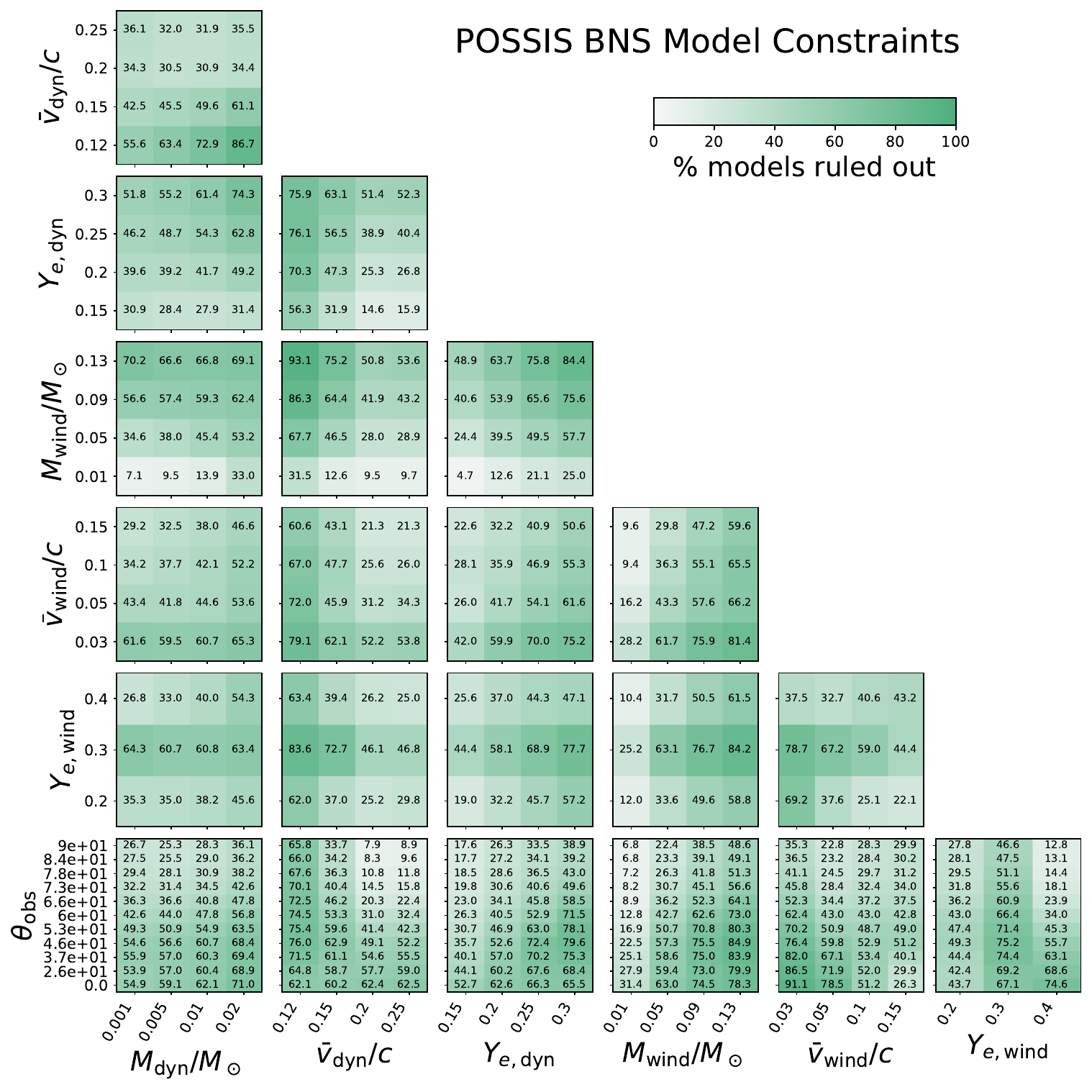}
    \caption{Figures showing the percentage of ruled-out kilonova models for each pair of parameters in the \textsc{possis} kilonova model grid (described in more detail in Sec.~\ref{sec:kn-models}).}
    \label{fig:corner-plot-possis}
\end{figure*}

\begin{figure*}
    \centering
    \includegraphics[width=\textwidth]{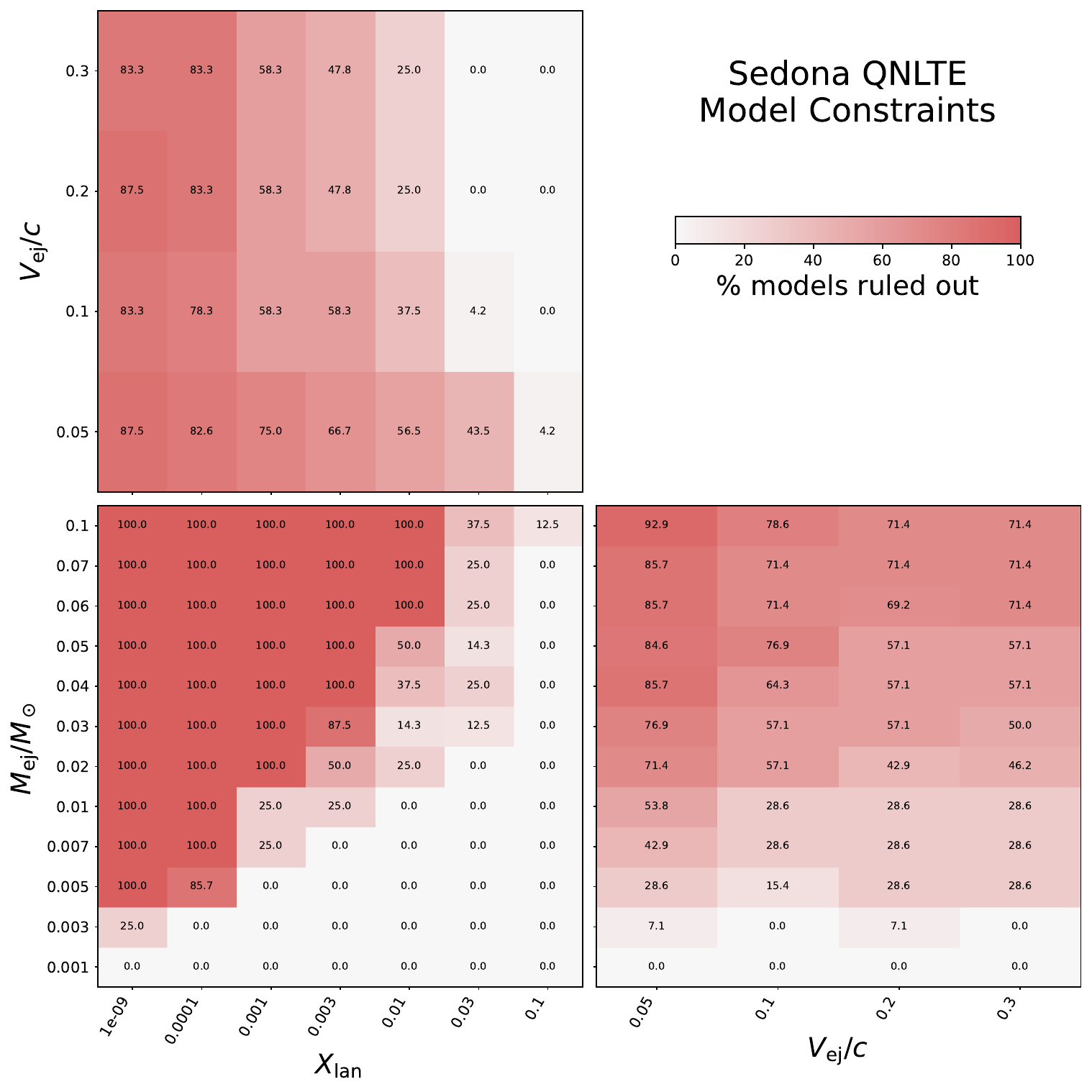}
    \caption{Figures showing the percentage of ruled-out kilonova models for each pair of parameters in the \texttt{Sedona} model grid (described in more detail in Sec.~\ref{sec:kn-models}).}
    \label{fig:corner-plot-sedona}
\end{figure*}

In order to understand how the Rubin limits translate to constraints on kilonova models, we compute ``corner plots" for both the \textsc{possis} and \texttt{Sedona} KN model grids, showing the percentage of ruled out kilonova models for each pair of parameters in each grid. We show these plots in Figures~\ref{fig:corner-plot-possis} and \ref{fig:corner-plot-sedona}, and describe the parameter constraints in the main text (Sec.~\ref{sec:kn-models}).

\section{Candidate tables}
Tables~\ref{tab:candidates} and \ref{tab:rubin-candidates} contain the coordinates, photometry, redshifts from Legacy Survey DR10, and rejection reasons for all of the candidates detected via our DECam$-$Rubin and Rubin$-$Rubin searches.
\begin{longrotatetable}
\begin{deluxetable}{ccccccccccccc}
\tablecaption{DECam$-$Rubin Candidates \label{tab:candidates}
}
\tablehead{
    \colhead{TNS Name} & \colhead{RA} & \colhead{Dec} & \colhead{MJD$_g$} & \colhead{$g$} & \colhead{$\sigma_g$} & \colhead{MJD$_i$} & \colhead{$i$} & \colhead{$\sigma_i$} & \colhead{z} & \colhead{z$_{unc}$} & \colhead{z$_{l95}$} & \colhead{Rejection} \\
    \colhead{} & \colhead{(deg)} & \colhead{(deg)} & \colhead{} & \colhead{(mag)} & \colhead{(mag)} & \colhead{} & \colhead{(mag)} & \colhead{(mag)} & \colhead{} & \colhead{} & \colhead{} & \colhead{} \\
}
\startdata
AT2025aill & 38.7231 & $$-57.9901$$ & 60994.10 & 23.88 & 0.09 & 60994.16 & 22.12 & 0.05 & 0.235 & 0.029 & 0.167 & far \\
AT2025aimp & 35.2965 & $$-52.4648$$ & 60994.10 & 22.55 & 0.03 & 60994.16 & 21.58 & 0.03 & 0.262 & 0.057 & 0.222 & far \\
AT2025aild & 30.4926 & $$-49.3871$$ & 60994.09 & 23.05 & 0.04 & 60994.16 & 21.84 & 0.04 & 0.183 & 0.067 & 0.053 & far \\
AT2024aeuy & 4.5991 & $$-44.9641$$ & 60994.06 & 22.47 & 0.05 & 60994.14 & 21.05 & 0.02 &  $$-$$ & $$-$$ & $$-$$ & old \\
AT2025aimx & 6.9966 & $$-45.6209$$ & 60994.07 & 22.23 & 0.05 & 60994.14 & 21.59 & 0.04 & 0.276 & 0.026 & 0.231 & far \\
AT2025aimi & 5.0418 & $$-43.5832$$ & 60994.06 & 22.03 & 0.03 & 60994.14 & 21.15 & 0.02 & 0.172 & 0.024 & 0.124 & far \\
AT2025adil & 4.9861 & $$-42.849$$ & 60994.06 & 20.26 & 0.01 & 61001.14 & 20.51 & 0.02 & - & - & - & fading/slow \\
AT2025aimj & 13.1101 & $$-40.5702$$ & 60994.09 & 22.24 & 0.03 & 60994.15 & 22.18 & 0.05 & 0.130 & 0.04 & 0.093 & far \\
AT2025aims & 14.8886 & $$-41.2259$$ & 60994.09 & 21.11 & 0.01 & 60994.15 & 20.99 & 0.02 & 0.154 & 0.02 & 0.116 & far \\
AT2025aile & 6.4582 & $$-39.459$$ & 60994.08 & 23.58 & 0.07 & 60994.14 & 21.96 & 0.04 & 0.185 & 0.025 & 0.138 & far \\
AT2025adkm & 7.7313 & $$-39.6507$$ & 60994.06 & 22.53 & 0.07 & 60994.14 & 20.52 & 0.01 & - & - & - & flat \\
AT2025ailh & 11.1327 & $$-37.4762$$ & 60996.11 & 21.03 & 0.01 & 60994.15 & 20.78 & 0.01 & 0.256 & 0.022 & 0.214 & far \\
AT2025aili & 352.8751 & $$-25.2769$$ & 60994.12 & 22.94 & 0.05 & 60994.18 & 21.88 & 0.06 & - & - & - & flat ($i$-band) \\
AT2025aimo & 350.4845 & $$-21.584$$ & 60994.12 & 22.87 & 0.04 & 60999.11 & 22.69 & 0.09 & - & - & - & fading/slow \\
AT2025ailo & 352.6156 & $$-21.3053$$ & 60994.12 & 23.33 & 0.06 & 60994.18 & 22.47 & 0.09 & - & - & - & fading/slow \\
AT2025aimm & 351.7215 & $$-21.3579$$ & 60994.12 & 22.97 & 0.05 & 60994.18 & 22.53 & 0.09 & 0.384 & 0.088 & 0.297 & far \\
AT2025xhb & 352.3902 & $$-20.988$$ & 60994.12 & 22.51 & 0.04 & 60994.18 & 21.35 & 0.03 & - & - & - & old \\
AT2025aazc & 351.2951 & $$-21.0291$$ & 60994.12 & 20.0 & 0.01 & 60994.18 & 19.45 & 0.01 & - & - & - & old \\
AT2025aimr & 342.8701 & $$-14.1804$$ & 60994.11 & 21.39 & 0.02 & 60994.17 & 21.23 & 0.04 & - & - & - & variable \\
AT2025vof & 352.0114 & $$-13.6978$$ & 60994.12 & 22.72 & 0.04 & 60994.18 & 22.06 & 0.06 & - & - & - & old \\
AT2025admd & 345.8632 & $$-11.0341$$ & 60996.09 & 20.18 & 0.01 & 60999.1 & 20.32 & 0.01 & - & - & - & fading/slow\footnote{As reported by \citet{Hall2026adtq} from the DECam data.} \\
AT2025aimn & 349.9407 & $$-11.7227$$ & 60994.12 & 21.58 & 0.02 & 60994.17 & 21.07 & 0.03 & 0.111 & 0.047 & 0.021 & fading/slow \\
AT2025adqf & 344.8881 & $$-9.4662$$ & 60994.11 & 21.87 & 0.02 & 60994.17 & 21.42 & 0.05 & - & - & - & fading/slow \\
AT2025wjk & 342.422 & $$-8.891$$ & 60994.11 & 23.26 & 0.1 & 60994.17 & 21.54 & 0.05 & - & - & - & old \\
AT2025adqe & 342.2308 & $$-0.6142$$ & 60994.11 & 22.48 & 0.04 & 60999.1 & 22.16 & 0.06 & 0.260\footnote{spectroscopic redshift from SDSS} & - & - & far \\
AT2025ailp & 36.1916 & $$-55.4659$$ & 60998.15 & 22.86 & 0.07 & 60994.16 & 21.44 & 0.03 & 0.159 & 0.017 & 0.127 & far\\
AT2025aimq & 33.1928 & $$-54.7575$$ & 60994.09 & 21.45 & 0.01 & 60994.16 & 21.26 & 0.02 & 0.196 & 0.154 & 0.526 & far \\
AT2025adin & 31.0235 & $$-51.6365$$ & 60994.09 & 20.26 & 0.01 & 60996.14 & 20.45 & 0.02 & - & - & - & fading/slow \\
AT2025aimy & 358.9653 & $$-29.1393$$ & 60994.13 & 22.37 & 0.02 & 60994.18 & 21.8 & 0.04 & - & - & - & fading/slow \\
AT2025ailr & 354.3794 & $$-21.466$$ & 60994.13 & 22.3 & 0.03 & 60996.17 & 21.86 & 0.08 & - & - & - & fading/slow\\
AT2025ailz & 349.9446 & $$-18.2149$$ & 60994.12 & 22.78 & 0.04 & 60996.17 & 21.67 & 0.06 & - & - & - & fading/slow \\
AT2025aima & 352.0986 & $$-18.2493$$ & 60994.12 & 21.57 & 0.02 & 60994.18 & 21.19 & 0.03 & - & - & - & flat ($g-$band) \\
AT2025abwx & 343.111 & $$-14.6323$$ & 60994.11 & 19.96 & 0.01 & 60994.17 & 19.66 & 0.01 & - & - & - & old \\
AT2025ailt & 342.219 & $$-8.3411$$ & 60999.06 & 20.52 & 0.01 & 61001.17 & 20.06 & 0.02 & 0.223 & 0.018 & 0.188 & far \\
AT2025aime & 341.6254 & $$-7.0032$$ & 60994.11 & 22.98 & 0.07 & 60999.1 & 21.37 & 0.03 & 0.241 & 0.010 & 0.223 & far \\
AT2025mii & 339.6744 & 0.2168 & 60994.11 & 21.52 & 0.02 & 60996.15 & 20.98 & 0.04 & - & - & - & old \\
AT2025aimz & 357.3972 & $$-28.2219$$ & 60994.13 & 23.55 & 0.07 & 60994.18 & 22.55 & 0.09 & 0.312 & 0.053 & 0.212 & far \\
AT2025aina & 347.8744 & $$-23.2679$$ & 60994.11 & 21.02 & 0.01 & 60994.18 & 21.33 & 0.03 & - & - & - & flat ($g-$band) \\
AT2025vyp & 12.8853 & $$-46.7011$$ & 60994.07 & 22.94 & 0.09 & 60994.15 & 20.87 & 0.02 & - & - & - & old \\
AT2025aimh & 13.7904 & $$-45.917$$ & 60994.09 & 23.39 & 0.06 & 60994.15 & 22.5 & 0.06 & 0.295 & 0.046 & 0.210 & far \\
AT2025aimg & 10.5375 & $$-41.0175$$ & 60994.07 & 22.54 & 0.07 & 60994.15 & 22.05 & 0.04 & - & - & - & flat ($r-$band) \\
AT2025ailv & 348.1483 & $$-10.4695$$ & 60994.12 & 22.65 & 0.04 & 60994.17 & 21.89 & 0.06 & 0.292 & 0.028 & 0.265 & far \\
AT2025aimf & 349.1835 & $$-9.0462$$ & 60996.10 & 22.5 & 0.05 & 60999.11 & 22.4 & 0.07 & - & - & - & fading/slow \\
AT2025aimd & 341.7576 & $$-5.2462$$ & 60994.11 & 22.26 & 0.03 & 60994.17 & 22.35 & 0.11 & 0.353 & 0.033 & 0.289 & far \\
AT2025aily & 1.4555 & $$-34.251$$ & 60994.13 & 23.11 & 0.05 & 60994.14 & 22.15 & 0.05 & 0.371 & 0.050 & 0.271 & far \\
AT2025aimb & 36.6153 & $$-52.9123$$ & 60994.09 & 22.79 & 0.04 & 60994.16 & 22.31 & 0.06 & 1.46 & 0.432 & 0.518 & far \\
AT2025ailn & 13.1636 & $$-45.0198$$ & 60994.09 & 22.84 & 0.04 & 60994.15 & 22.43 & 0.06 & 0.470 & 0.122 & 0.109 & far \\
AT2025ailk & 13.4689 & $$-41.8303$$ & 60994.09 & 21.97 & 0.02 & 60998.19 & 21.57 & 0.05 & 0.422 & 0.049 & 0.300 & far \\
AT2025aimt & 13.6167 & $$-39.7345$$ & 60994.09 & 23.13 & 0.05 & 60994.15 & 22.39 & 0.06 & 0.324 & 0079 & 0.220 & far \\
AT2025ailq & 4.7717 & $$-34.3991$$ & 60994.13 & 21.9 & 0.02 & 60994.14 & 21.98 & 0.05 & 0.380 & 0.079 & 0.210 & far \\
AT2025aimc & 350.1702 & $$-12.5501$$ & 60994.12 & 23.07 & 0.08 & 60999.11 & 22.44 & 0.08 & 0.511 & 0.084 & 0.299 & far \\
AT2025aimu & 349.0499 & $$-11.0721$$ & 60994.12 & 23.62 & 0.09 & 60994.17 & 21.91 & 0.06 & 0.246 & 0.030 & 0.200 & far \\
AT2025aimk & 338.775 & $$-3.2786$$ & 60994.11 & 22.33 & 0.03 & 60996.15 & 21.83 & 0.08 & 0.284 & 0.033 & 0.223 & far \\
AT2025ailu & 349.9378 & $-11.0639$ & 60994.12 & 23.2 & 0.07 & 60994.17 & 21.93 & 0.06 & 0.325 & 0.033 & 0.269 & far \\
AT2025ailm & 33.0616 & $-54.6792$ & 60994.09 & 23.46 & 0.06 & 60994.16 & 22.4 & 0.06 & 0.494 & 0.060 & 0.363 & far \\
AT2025ailc & 33.8628 & $-49.8144$ & 60994.09 & 22.12 & 0.02 & 60994.16 & 22.01 & 0.04 & 0.355 & 0.029 & 0.296 & far \\
AT2025ails & 1.8871 & $-35.6877$ & 60994.13 & 22.9 & 0.04 & 60994.14 & 22.36 & 0.07 & 0.438 & 0.028 & 0.375 & far \\
AT2025ailj & 5.0313 & $-35.5348$ & 60994.13 & 22.18 & 0.03 & 60994.14 & 21.83 & 0.04 & 0.287 & 0.036 & 0.219 & far \\
AT2025aimv & 349.8256 & $-11.5522$ & 60994.12 & 23.44 & 0.08 & 60994.17 & 22.24 & 0.07 & 0.441 & 0.073 & 0.284 & far \\
AT2025aimw & 338.0421 & $-6.4624$ & 60994.11 & 21.82 & 0.02 & 60999.1 & 21.61 & 0.06 & 0.323 & 0.034 & 0.258 & far \\
AT2025ailw & 341.7785 & $-5.2592$ & 60994.11 & 22.68 & 0.04 & 60994.17 & 22.17 & 0.09 & 0.345 & 0.054 & 0.263 & far \\
AT2025adjw & 33.5605 & $-54.15$ & 60994.09 & 21.82 & 0.02 & 60994.16 & 21.56 & 0.03 & 0.314 & 0.028 & 0.249 & far \\
AT2025aiki & 3.9504 & $-42.2778$ & 60994.06 & 21.98 & 0.03 & 60994.14 & 21.68 & 0.04 & 0.350 & 0.034 & 0.290 & far \\
AT2025aiml & 4.8617 & $-35.0092$ & 60994.13 & 21.31 & 0.01 & 60994.14 & 21.67 & 0.04 & 1.049 & 0.229 & 0.791 & far \\
AT2025ailg & 340.7488 & $-1.6196$ & 60994.11 & 21.99 & 0.03 & 60996.15 & 21.78 & 0.08 & 0.875 & 0.090 & 0.689 & far \\
AT2025ailf & 11.8653 & $-44.0097$ & 60994.07 & 22.43 & 0.07 & 60994.15 & 22.3 & 0.06 & 0.305 & 0.139 & 0.231 & far \\
AT2025ailx & 345.1107 & $-9.1446$ & 60994.11 & 22.23 & 0.03 & 60994.17 & 21.47 & 0.05 & 0.430 & 0.051 & 0.332 & far \\
\enddata
\end{deluxetable}
\end{longrotatetable}
\begin{longrotatetable}
\begin{deluxetable}{ccccccccccccc}
\tablecaption{S251112cm Candidates \label{tab:rubin-candidates}
}
\tablehead{
    \colhead{TNS Name} & \colhead{RA} & \colhead{Dec} & \colhead{MJD$_g$} & \colhead{$g$} & \colhead{$\sigma_g$} & \colhead{MJD$_i$} & \colhead{$i$} & \colhead{$\sigma_i$} & \colhead{z} & \colhead{z$_{unc}$} & \colhead{z$_{l95}$} & \colhead{Rejection} \\
    \colhead{} & \colhead{(deg)} & \colhead{(deg)} & \colhead{} & \colhead{(mag)} & \colhead{(mag)} & \colhead{} & \colhead{(mag)} & \colhead{(mag)} & \colhead{} & \colhead{} & \colhead{} & \colhead{} \\
}
\startdata
AT\,2025adrb & 350.76668 & $$-19.864272$$ & 60994.12 & 20.86 & 0.009 & 60994.18 & 20.88 & 0.022 & -- & -- & -- & old\footnote{As reported by \citet{Hall2026adtq} from the DECam data.} \\
AT\,2025abcj & 10.58197 & $$-45.278405$$ & 60994.07 & 20.48 & 0.009 & 61006.15 & 19.66 & 0.007 & 0.134 & 0.026 & 0.049 & AGN-like \\
AT\,2025andz & 11.80694 & $$-45.270008$$ & 60994.07 & 20.56 & 0.011 & 60994.15 & 20.60 & 0.012 & -- & -- & -- & fading/slow \\
AT\,2025anea & 14.45784 & $$-47.574563$$ & 60994.09 & 21.69 & 0.015 & 60996.13 & 20.37 & 0.014 & 0.905 & 0.240 & 0.513 & flat \\
AT\,2025aneb & 355.38226 & $$-25.404650$$ & 60994.13 & 23.12 & 0.047 & 60994.18 & 22.51 & 0.085 & -- & -- & -- & far \\
AT\,2025agaq & 37.17434 & $$-60.249247$$ & 60994.10 & 20.81 & 0.009 & 60994.16 & 20.31 & 0.011 & 0.246 & 0.101 & 0.087 & old \\
AT\,2025acnk & 14.99889 & $$-48.226529$$ & 60994.09 & 18.43 & 0.002 & 60994.15 & 18.92 & 0.004 & 0.123 & 0.163 & 0.025 & old \\
SN\,2025zlz & 38.09278 & $$-58.018908$$ & 60994.10 & 19.80 & 0.005 & 60996.14 & 18.36 & 0.003 & 0.030\footnote{spectroscopic redshift from Magellan/Baade+IMACS, on TNS} & -- & -- & SN Ia \\
AT\,2025aawh & 351.72005 & $$-29.718760$$ & 60994.12 & 20.65 & 0.008 & 60994.18 & 19.60 & 0.008 & -- & -- & -- & old
\enddata
\end{deluxetable}
\end{longrotatetable}




\end{document}